\documentclass{aa}

\usepackage{graphicx}
\usepackage{txfonts}
\ifdefined\pdfmapfile\pdfmapfile{+txfonts.map}\fi
\usepackage{lipsum}
\usepackage{subcaption}         
\usepackage{lscape}             
\usepackage{placeins}           

\usepackage{amsmath}
\usepackage{xcolor}
\usepackage{multirow}
\usepackage{natbib}

\graphicspath{{./}{./}}

\newcommand{\rhigh}{R_\mathrm{high}}
\newcommand{\rlow}{R_\mathrm{low}}

\newcommand{\mm}[1]{\color{black}  #1 \color{black}}

\begin{document}

   \title{Bondi–Hoyle–Lyttleton Magnetically Arrested Flow}
  \subtitle{Example of a strongly magnetized black hole accretion flow with reduced variability}

%
%
%

   \author{M. Moscibrodzka\inst{1}\corrauth{M.Moscibrodzka@astro.ru.nl}
        \and G.N. Wong\inst{2,3}
    }
   \institute{Department of Astrophysics/IMAPP, Radboud University, P.O. Box 9010, 6500 GL Nijmegen, The Netherlands
        \and Leinweber Forum for Theoretical Physics, Princeton University, Princeton NJ 08544, USA
        \and School of Natural Sciences, Institute for Advanced Study, 1 Einstein Drive, Princeton, NJ 08540, USA}

   \date{Received November 30, 2026}

\abstract
   {Magnetically arrested discs (MADs) around black holes are characterized by dynamically
   important magnetic fields and the formation of magnetically driven jets.
   These systems are often studied in simulations initialized with a
   large-scale torus and a prescribed magnetic field configuration. However,
   MAD states can also arise in alternative accretion scenarios, such as
   magnetized Bondi--Hoyle--Lyttleton (BHL) accretion.}
   {We investigate the variability of the electromagnetic emission
     produced by MADs arising from BHL accretion, with the aim of determining
     whether their variability properties differ from those of
     conventionally simulated torus-fed MADs.}
   {We perform general relativistic magnetohydrodynamic simulations
     of BHL accretion using the \texttt{AthenaK} code. We subsequently
     post-process the simulations with the general relativistic ray-tracing
     code \texttt{ipole} to produce synthetic images and light curves from
     plasma on black hole horizon scales.}
   {We find that BHL-fed MADs exhibit lower variability than
     torus-fed MADs, as quantified by the fractional root-mean-square (rms) variability
     measured over $\sim 530M$ intervals. In the most extreme cases, the mean
     fractional rms variability decreases to $0.04\pm0.026$, approximately a
     factor of four lower than measured in analogous torus-fed MADs. We attribute this reduced variability to
     a combination of effects related to the overall geometry of the model.}
   {These results may have implications for the interpretation
     and modelling of Sagittarius A* (Sgr A*) at the Galactic Centre.}
   \maketitle
\nolinenumbers
\section{Introduction}


The Bondi--Hoyle--Lyttleton (hereafter BHL) accretion model describes accretion onto a body immersed in a uniformly flowing, homogeneous gas. It is
a classical model of accretion flow with applications including black hole
accretion \citep{edgar:2004}. While the hydrodynamic version of the model
admits analytic solutions, the magnetized case generally requires numerical
treatment. In the presence of strong magnetic fields and a rapidly spinning
black hole, BHL accretion can even produce a relativistic jet and can enter
the magnetically arrested disk-like (MAD-like) state, characterized by
reconnection of magnetic fields from the funnel region and episodic magnetic
flux eruptions \citep{kim:2025}.

In this work, we calculate the radiation emitted by relativistic, strongly
magnetized BHL flow (hereafter, BHL-MAD) onto a spinning black hole.  We find
that BHL-MAD exhibits significantly lower total flux variability in comparison
to standard torus-MAD models \citep{EHTC:2022V}.  Our results have implications for the
Galactic Center black hole, Sgr A*, which was recently imaged by the Event
Horizon Telescope (EHT). EHT observations indicate that Sgr A* exhibits
several characteristics consistent with MAD accretion, while its observed
variability is a factor of 2–3 lower than that predicted by matching torus-MAD
models \citep[e.g.,][]{alma_2018:2026}. This discrepancy is commonly referred to as the variability excess
\citep[see section 5.3 in][]{EHTC:2022V}. Here, we show that BHL-MAD models
exhibit approximately a factor of $>2$ lower variability compared to standard
MAD models. This reduction is substantially more significant than that found
in other proposed solutions of the crisis. We therefore suggest that the
variability crisis in Sgr A* may be related to the initial/boundary conditions
rather than to approximations made in GRMHD modeling.

The article is organized as follows. We describe BHL model simulations in
Section~\ref{sec:model}. In Section~\ref{sec:results} we describe the model
dynamics, show a sample of model light curves and explain their lower
variability. We conclude with a discussion of implications in
Section~\ref{sec:discussion}.

\section{Simulation setup and fiducial parameters}\label{sec:model}

We simulate the magnetized BHL accretion onto a spinning black hole using the
\texttt{AthenaK} numerical code \citep{stone:2024}. Our computational domain spans
$[-1024M,1024M]^3$ where $M \equiv GM/c^2$ is a distance in the geometrized unit
system where $G=c=1$. In our setup the code solves the ideal GRMHD equations
on a Cartesian grid with a base resolution of $256^3$ grid points and 8 levels
of grid refinements around the black hole located at the grid origin. Near the
black hole, each $M$ is resolved by 32 zones.


Our choices for other numerical
algorithms/parameters are standard for geometrically thick accretion disk
models: we use the second order Runge--Kutta scheme for time stepping,
piecewise parabolic reconstruction for spatial reconstruction of fluxes, and
an HLLE Riemann solver. Magnetic fields are evolved using the constrained
transport scheme. The gas obeys an ideal equation of state, where the gas pressure $P$ and
internal energy of gas $e$ are related via $P=(\gamma_{\rm ad}-1)e$ with
$\gamma_{\rm ad}$ - the adiabatic index.

To set up the initial conditions of the relativistic magnetized BHL simulation, we
closely follow \citet{kim:2025} and adopt their fiducial run model
parameters. The simulation is carried out in a Kerr background metric described by
Cartesian Kerr-Schild coordinates with dimensionless black hole spin parameter
$a_*=0.9375$.
The BHL accretion radius, defined as $R_{\rm
  a}=2GM/v_{\infty}^2$ is set to $200M$, which defines the velocity of the
background gas, $v_{\infty}=0.1$, where the unit of the velocity is the speed
of light, $c$. The corresponding primitive three-velocity vector is defined in
\texttt{AthenaK} as
$u^{i'}=(-v_\infty/\sqrt{1-v_\infty^2},0,0)$.
The code's primitive three-velocity $u^{i'}$ is the normal-frame spatial
velocity related to the fluid four-velocity by $u^{i'}=u^i+\beta^iu^0$,
where $\beta^i$ is the usual shift.

The simulation assumes an initially uniform density,
$\rho_\infty=10^{-3}$, and is parametrized by a uniform sound speed,
$c_{s,\infty}=0.05$,
where the sound speed is expressed in units of $c$.
The corresponding internal energy density
of gas is initially also uniform and is given by
$e_\infty=\frac{c_{s,\infty}^2 \rho_\infty}{\gamma_{\rm ad}(\gamma_{\rm ad}-1-c_{s,\infty}^2)}$,
where $\gamma_{\rm ad}=5/3$.
With these assumptions, the Mach number of the background gas is therefore 2.0
and it is expected that a shock will form around the central black hole.

The initial conditions for the magnetic three-vector field are as follows:
$B^i=B_0(0,\sin\theta_B,\cos \theta_B)$,
where we assume the magnetic field orientation to be horizontal with respect
to the black hole spin axis, i.e., $\theta_B=90^\circ$. The magnetic field
strength $B_0$ is set via the plasma $\beta$ parameter defined as:
$\beta_{\infty}\equiv\frac{P_{\rm gas}}{P_{\rm B}}=\frac{P_\infty}{B_\infty^2/2}=\frac{(\gamma_{\rm ad}-1)e_{\infty}}{B_0^2 /(1-v_\infty^2)/2}$,
where $\beta_\infty=10$. This procedure is in agreement with Eqs.~22 and 23 of \citet{kim:2025}.

The above gas and magnetic field conditions are constantly updated at the
outer $x_1$ boundary. During the simulation, the code imposes an upper limit on
the Lorentz factor of the gas $W_{\rm max}=20$. We set the density floor
$\rho_{\rm floor}=10^{-7}\rho_{\infty}$ and the pressure floor $P_{\rm gas,
  floor}= (\gamma_{ad}-1) \rho_{\rm floor}/3$.

For the assumed background conditions, the accretion timescale is $\tau_{\rm a}=R_{\rm
  a}/v_{\infty}=2GM/v_{\infty}^3=2,000M$, where $M\equiv GM/c^3$ is a unit of
time in the geometrized unit system. For this reason, the simulation run time
is set to $t_{\rm f}=40,000M$ corresponding to 20 accretion timescales.

We postprocess the BHL simulation with the general relativistic ray-tracing
code {\tt ipole} \citep{moscibrodzka:2018} to generate emission maps and
light curves (from $10{,}000M$ to $40{,}000M$) at the EHT observing frequency $f=230$~GHz. The imaging
field of view is $40M$ with a resolution of $128^2$ pixels. The emission model
is limited to the region $r<100M$ and assumes synchrotron emission from
electrons with a thermal energy distribution. Magnetic fields, densities,
and gas pressure are given by the simulation. The emitting electron
temperatures have to be assumed. Electron temperatures are defined by the
ion-to-electron temperature ratio proposed by \citet{moscibrodzka:2016},
$R(\beta) \equiv T_{\rm{p}}/T_{\rm{e}} = R_{\rm{high}}\, \beta^2/(1+\beta^2)+R_{\rm{low}}/(1+\beta^2)$
where the parameters $\rlow$ and $\rhigh$ are temperature ratios that describe the
proton-to-electron temperature ratio in strongly magnetized regions (low plasma $\beta$) and
weakly magnetized (high plasma $\beta$), respectively.
To evaluate $T_{\rm e}$, we assume $\rlow=1$ and $\rhigh=(1,10,40,160)$
and $T_{\rm p}$ is calculated from the total pressure and density of
the GRMHD simulation. The $T_{\rm p}$ in the highly magnetized jet
region is not realistic, we assume that matter where $B^2/\rho\ge1$ does not
emit radiation. 
{\tt ipole} scales the GRMHD model to physical size by assuming a black hole mass of
$M=4.1\times10^{6} M_\odot$ (Galactic center supermassive black hole). The dimensionless density and magnetic field strength in the simulation are
scaled in {\tt ipole} using the ${\mathcal M}_{\rm unit}$ parameter to roughly recover an approximately 2 Jy flux
observed at 230~GHz in the modeled source. The polar viewing angle of the synthetic
observation is set to range from $i=90^\circ$ to $170^\circ$. The azimuthal
viewing angle is $\phi_{\rm cam}=60^\circ$.
All radiative transfer parameters and procedures are standard and
identical to those used in our previous theoretical investigations of Sgr~A* \citep[e.g.][]{EHTC:2022V,EHTC:2024VIII}.

\section{Results}\label{sec:results}

\subsection{Gas and magnetic field dynamics}

\begin{figure}[t!]
  \includegraphics[width=0.95\linewidth]{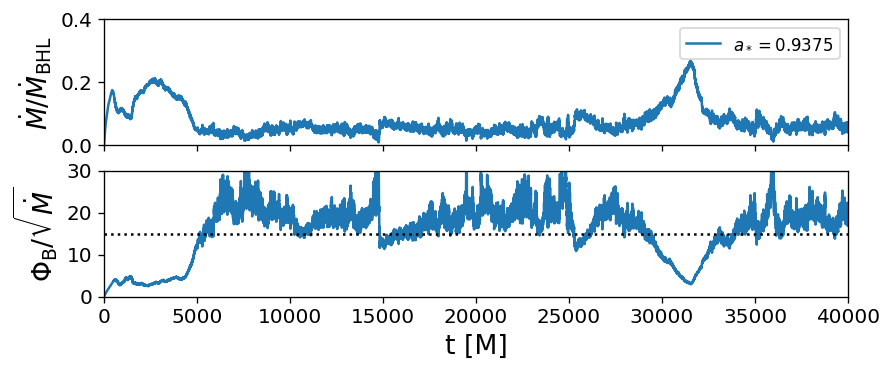}
  \caption{Evolution of the normalized accretion rate at the black hole event
    horizon (top panel) and evolution of the dimensionless magnetic
    field flux accumulated at the black hole event horizon (bottom panel).}\label{fig:1}
\end{figure}

\begin{figure*}
  \centering
  \includegraphics[width=0.21\linewidth,trim={0cm 0cm 0cm 0cm},clip]{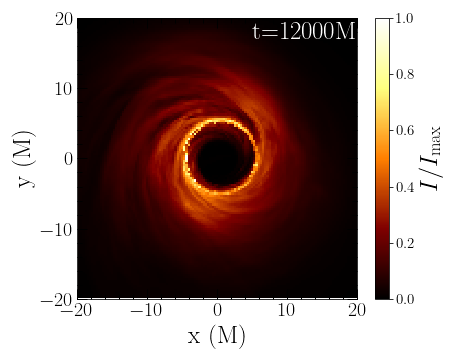}
  \includegraphics[width=0.21\linewidth,trim={0cm 0cm 0cm 0cm},clip]{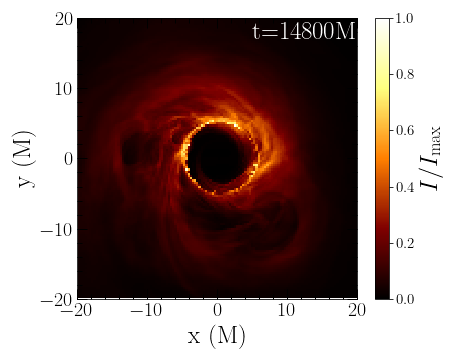}
  \includegraphics[width=0.21\linewidth,trim={0cm 0cm 0cm 0cm},clip]{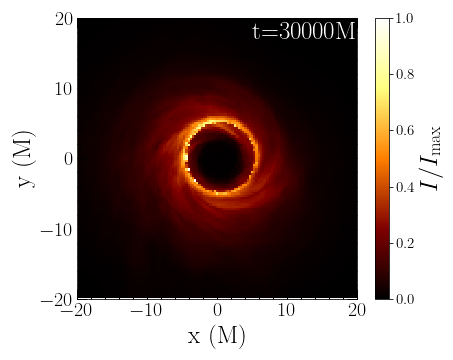}
  \includegraphics[width=0.21\linewidth,trim={0cm 0cm 0cm 0cm},clip]{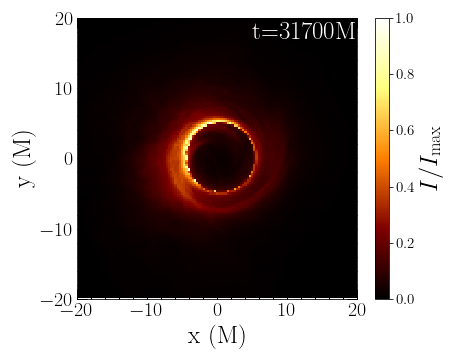}\\
  \includegraphics[width=0.21\linewidth,trim={0cm 0cm 0cm 0cm},clip]{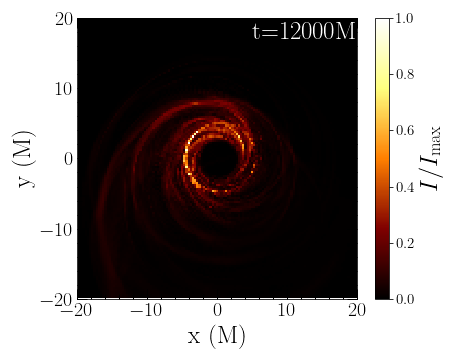}
  \includegraphics[width=0.21\linewidth,trim={0cm 0cm 0cm 0cm},clip]{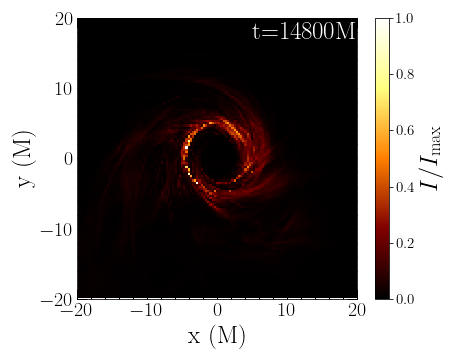}
  \includegraphics[width=0.21\linewidth,trim={0cm 0cm 0cm 0cm},clip]{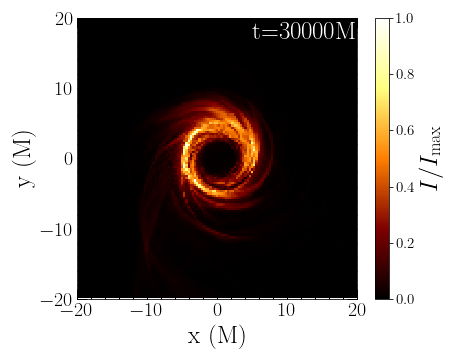}
  \includegraphics[width=0.21\linewidth,trim={0cm 0cm 0cm 0cm},clip]{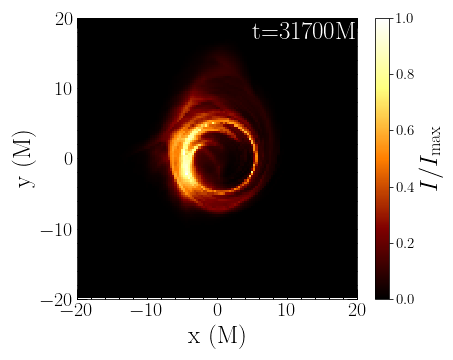}
  \includegraphics[width=0.8\linewidth,trim={0cm 0cm 0cm 0cm},clip]{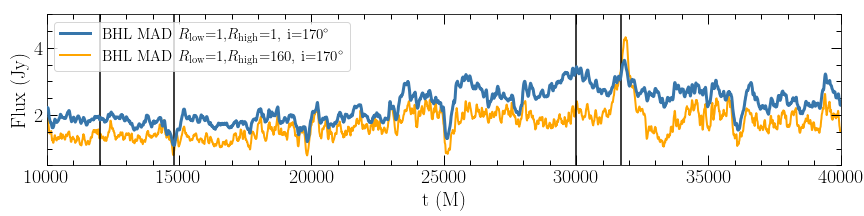}
\caption{The least variable (blue) and most variable (orange) light curves of the BHL-MAD model at a viewing angle of $i=170^\circ$.
  The upper panels show snapshot images of the least and the most varying model
  ($\rhigh=1$ in the top and $\rhigh=160$ below) at four
  times marked with black vertical lines in the lower panel.}\label{fig:2}
\end{figure*}

The general evolution of our BHL simulation is consistent with the findings reported by \citet{kim:2025}.

In Figure~\ref{fig:1} we show the time evolution of the mass accretion rate and the
magnetic field flux threading the event horizon of the black hole. The accretion rate is
normalized to the classical non-magnetized accretion rate in the BHL model,
$\dot{M}_{\rm BHL} = \pi R_{\rm a}^2 \rho_\infty v_\infty$. The normalized
magnetic field flux is calculated via the usual definition $\phi_{\rm B}
\equiv \Phi_{\rm B}/\sqrt{\dot{M}}$, where $\Phi_{\rm B}=1/2 \oint |B^r|
\sqrt{-g} d\theta d\phi$ is the magnetic field flux on the event
horizon. After the initial transient relaxes,
the simulation enters a magnetically arrested disk-like (MAD-like) phase until $t\approx 30,000M$ when on average $\phi_{\rm B} \sim
15-20$. After that long period, the flow transitions to the Standard and Normal
Evolution-like (hereafter SANE-like) phase during which the magnetic field
flux at the horizon drops to a minimum of about $\phi_{\rm BH} \sim 3$ and the
mass accretion rate onto the black hole increases by a factor of 2. After
approximately one accretion time-scale, the MAD-like accretion is restored and continues until
the end of the simulation at $t=40,000M$.

After an initial period of horizontal magnetic field accretion, on small scales
the spinning black
hole builds up a vertical $B$-field component within 2 accretion
timescales. During the MAD-like phase, a quasi-disk is formed around the black
hole with bipolar jets perpendicular to the disk plane.
The jet regions are well evacuated and hence strongly magnetically dominated.
During the SANE-like phase the jet is suppressed and the matter
flowing into the black hole through the former funnel regions is responsible for the mass
accretion rate increase. After the end
of SANE-like accretion, the strongly magnetized jet is recovered with reversed\footnote{Our resolution study indicates that the time of the flip is resolution dependent
so the duration of the MAD phase originally reported by \citet{kim:2025} ($\sim
13,000M$) of accretion may not be accurate. In our higher resolution model compared to
\citet{kim:2025}, the jet polarity flip occurs much later
in the simulation evolution.}
polarity of the magnetic fields (see Figure~\ref{fig:app1} in the appendix).
During the MAD phase the magnetic fields of the jet undergo reconnection
followed by
a magnetic flux eruption into the accretion region, which is typical of MAD models. The ram pressure from the incoming gas
does not allow the flux tube to mix with the accretion flow and after some
rotation the flux tube is pushed away from the black hole, never to return (see Figure~\ref{fig:app2} in the appendix).

On larger scales the accretion flow produces an oblique shock, as expected. The shock surface is
dynamic and it responds to the variability of the inner accretion
flow. On large scales, the jets produced by the inner flow are not
perpendicular to the equatorial plane.
Figure~\ref{fig:app3} in the Appendix displays the density maps and magnetization maps on
larger scales during the MAD-like phase demonstrating the jet bending.

\begin{figure}
  \centering
  \includegraphics[width=0.32\linewidth,trim={0cm 0cm 0cm 0cm},clip]{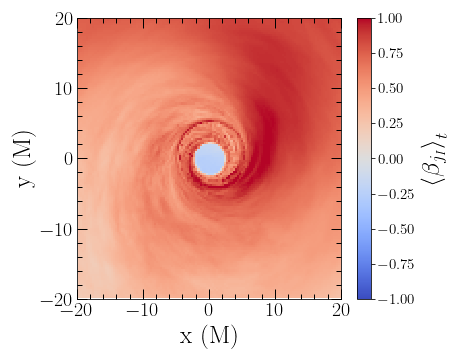}
  \includegraphics[width=0.32\linewidth,trim={0cm 0cm 0cm 0cm},clip]{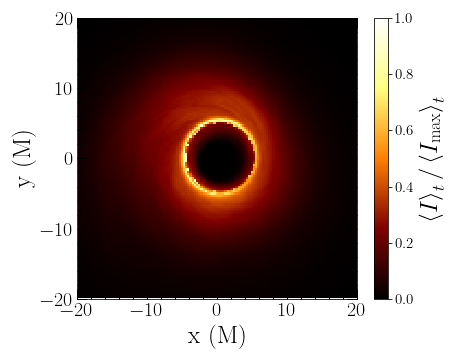}
  \includegraphics[width=0.32\linewidth,trim={0cm 0cm 0cm 0cm},clip]{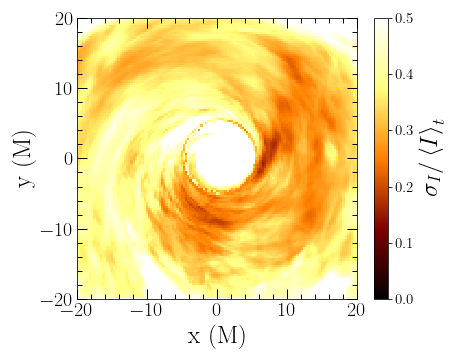}
  \caption{From left to right: time-averaged $\beta$ plasma parameter of gas in the main emitting regions; time-averaged total intensity map; normalized standard deviation from
    the time-averaged total intensity map. Model parameters are $i=170^\circ$,
  $\rhigh=1$, $\rlow=1$ and time-averaging is done over $\Delta t
    =10,000-40,000M$ using snapshots every $1000M$.}\label{fig:3}
\end{figure}

\subsection{Observed variability}

\begin{table}
\centering
  \begin{tabular}{ccccc}
    $R_{\rm low}$ & $R_{\rm high}$ & $i$ &$\mathcal{M}_{\rm unit}$ &
    $(\sigma/\mu)_{\rm 530M}$ \\
    \hline
    1 & 1 & $170^{\circ}$ & $1.2\times10^{18}$&$0.045\pm0.029$\\
    1 & 10 & $170^{\circ}$ & $2.5\times10^{18}$&$0.07\pm0.04$\\
    1 & 40 & $170^{\circ}$ & $5\times10^{18}$&$0.09\pm0.046$\\
    1 & 160 & $170^{\circ}$ & $9\times10^{18}$&$0.11\pm0.05$\\
    \hline
    1 & 1 & $130^{\circ}$ & $1.2\times10^{18}$&$0.04\pm0.026$\\
    1 & 10 & $130^{\circ}$ & $2.5\times10^{18}$&$0.06\pm0.039$\\
    1 & 40 & $130^{\circ}$ & $5\times10^{18}$&$0.09\pm0.046$\\
    1 & 160 & $130^{\circ}$ & $9\times10^{18}$&$0.11\pm0.05$\\
    \hline
    1 & 1 & $90^{\circ}$ & $1\times10^{18}$&$0.041\pm0.024$\\
    1 & 10 & $90^{\circ}$ & $2\times10^{18}$&$0.07\pm0.038$\\
    1 & 40 & $90^{\circ}$ & $4\times10^{18}$&$0.09\pm0.045$\\
    1 & 160 & $90^{\circ}$ & $9\times10^{18}$&$0.11\pm0.05$\\
    \hline
  \end{tabular}
\caption{List of radiative transfer parameters used to generate light curves
  from the BHL simulations. The last column reports the
  mean and standard deviation of our variability metric, $(\sigma/\mu)_{\rm
    530M}$, calculated over the interval $10{,}000$--$40{,}000M$.}\label{tab:1}
\end{table}

Figure~\ref{fig:2} displays total intensity images and total intensity light
curves of the BHL-MAD model for two chosen sets of radiative transfer parameters.
To characterize variability, we compute $\sigma/\mu$, the ratio of the standard deviation $\sigma$ to the mean total intensity $\mu$ within $530M$ intervals (approximately three hours for the Galactic Center).
The mean values of $\sigma/\mu$ (based on 56 samples between $t=10,000M$ and $t=40,000M$) are reported for various radiative transfer
parameters in Table~\ref{tab:1}. The variability of the models increases with $\rhigh$ and seems independent of
the viewing angle and the mean values of $\sigma/\mu$ range from 0.04 to
0.1.

The images of the model shown in Figure~\ref{fig:2} also indicate that most
of the emission at 230 GHz is produced by a near horizon accretion flow and models
with higher $\rhigh$ parameter are more compact which explains their
slightly greater variability in comparison to more extended, $\rhigh=1$ models.
Flux eruptions are more evident in images with $\rhigh=1,10$, as expected. During the
SANE-like phase of accretion, for $\rhigh=40,160$ parameters, one may observe
a gradual increase and then decrease of total flux by a factor of two. This
feature is missing in all $\rhigh=1,10$ models. During the SANE-like
accretion period the image morphology changes from the fan-like, typical for
disk images, into something else.

It is worth noting that in the BHL simulation there are times when the
variability of a light curve is slightly elevated (e.g., around $t=15,000$,
$t=20,000$ or $t=25,000$ the $\sigma/\mu$ coefficient rises above 0.1 even if
the mean values are smaller by a factor of three). Such
enhanced flux fluctuations (mostly dips in the light curve) are always associated with more prominent magnetic flux
eruptions into the accretion flow.

  
\section{Discussion}\label{sec:discussion}

Previous work has suggested various possibilities to reduce variability of MAD
models. They include adiabatic index effects caused by the two-temperature
character of accretion flows in strongly sub-Eddington systems
\citep{salas:2025,gammie:2025}, quite high $\rlow$ and $\rhigh$ values which increase
the optical thickness of models \citep{chan:2024}, helium nuclei as ions
instead of protons \citep{wong:2022}, non-ideal GRMHD effects
\citep{dhruv:2025} or additional, more stable (possibly extended) emission
contributing to the Sgr~A* light curves, not captured by the EHT observations
\citep{EHTC:2022V}. Here we add another possibility to the above list,
namely, alternative initial and boundary conditions of the MAD solution.
\mm{We note that \citet{murchikova:2022} proposed a similar idea in the context
  of Sgr~A* where alternative MAD solution arose from stellar-wind-fed
  accretion flow \citep{ressler:2020}. They
  obtained a less-varying MAD as well but from far more complex boundary
  conditions compared to our simple setup.}

Although strongly magnetized BHL flows show substantial variability in the
horizon magnetic flux and mass accretion rates they are remarkably less variable
in the total flux compared to other proposed solutions.
For comparison, in standard torus-MAD models
the total flux mean value of $\sigma/\mu$ ranges from 0.18 to 0.27 (for $\rhigh=1$ and
$\rhigh=160$ parameters, respectively, see Table~2 in \citealt{salas:2025} where
the same variability metric is reported for torus-MAD models with the same adiabatic index as used here $\gamma_{ad}=5/3$). Evidently our BHL-MAD model exhibits variability lower by up to a factor of a few than in the torus-MAD and lower variability in
comparison to the two-temperature torus-MADs with varying adiabatic index \citep{salas:2025}.
\mm{\citet{murchikova:2022} uses a different variability metric and a different
  $\gamma_{ad}=13/9$, so it is difficult to compare variability of our models to theirs.}

We speculate that the 230~GHz emission in our BHL-MAD models is less variable
due to a combination of effects. The
boundary conditions in the model continuously supply gas with the same properties.
This plasma has a higher plasma $\beta$ and approaches the black hole from a
certain angle set by the overall geometry of the flow.
Figure~\ref{fig:3} shows synchrotron-emissivity-weighted, time-averaged
$\beta$ parameter (defined as $\beta_{j_I}=\int \beta j_I
d\lambda/\int j_I d\lambda$) within the field of view, as well as averaged total
intensity and normalized standard deviation from the averaged total intensity over the interval $10{,}000$--$40{,}000M$. Evidently, the image intensity variation
anti-correlates with the high $\beta$ plasma inflow. This effect is expected to be the most visible in $\rhigh=1, 10$ models
where more emission is coming from the high $\beta$ plasma. This is in
agreement with variability increase with $\rhigh$ parameter.

The boundary conditions also modify the dynamics
of the magnetic flux eruptions: once magnetic field erupts it does not mix with the
gas in the vicinity of the horizon, and instead it is carried downstream (see
Figure~\ref{fig:app2}). Overall, reduced accretion variability results in a steadier jet, hence even for $\rhigh=40, 160$ the emission variability is
reduced. The variability of the flow could be characterized using the
same metric as for the light curves. In the BHL-MAD model the $\sigma/\mu$ for
$\dot{M},\Phi_B,\phi_B$ are all approximately half those in the torus-MAD models
(see \citealt{wong:2026} and Appendix~\ref{app2} where we show these metrics
and the independence of these results from the numerical parameters of the simulations).


Although our results appear to be converged with respect to the
numerical resolution, the physical parameters
of the GRMHD simulation are arbitrarily chosen, and the model we have considered may not fit
all observed characteristics of Sgr A* emission. Different flow
parameters (velocity of the background gas as well as its speed of sound,
magnetic field strength and orientation in particular) may alter the
characteristics of the emitted radiation. Further investigation of all
possibilities is beyond the scope of the present work, which is primarily
meant to highlight slowly varying MADs rather than carry out a full parameter survey for the
models.

\begin{acknowledgements}
The GRMHD simulations were performed on the Luxembourg national supercomputer
MeluXina (award EHPC-REG-2026R01-002) and the Delta advanced computing and data resource, supported by the
U.S. National Science Foundation (award OAC 2005572) and the State of
Illinois, through ACCESS allocation PHY240218.  The authors gratefully
acknowledge the LuxProvide teams for their expert support.  G.N.W.~gratefully
acknowledges support from the Leinweber Forum for Theoretical Physics.  MM
acknowledges support from the Dutch Research Council (NWO) Athena Award.
\end{acknowledgements}

%
  \bibliographystyle{aa} 
  \bibliography{local.bib} 

\begin{appendix}




\section{Accretion flow on horizon and non-horizon scales}\label{app}

\begin{figure*}[ht]
\def\arraystretch{0.0}
\centering
\setlength{\tabcolsep}{0.0pt}
\begin{tabular}{cccccc}
 $0.2\tau_{a}=400M$ & $0.8\tau_{a}=1600M$  &$1.8\tau_{a}=3600M$& $15\tau_{\rm a}=30,000M$&$15.7\tau_{\rm a}=31,550M$&$17\tau_{\rm a}=34,000M$\\
\includegraphics[width=0.16\linewidth,trim={1.4cm 0 2.5cm 0},clip]{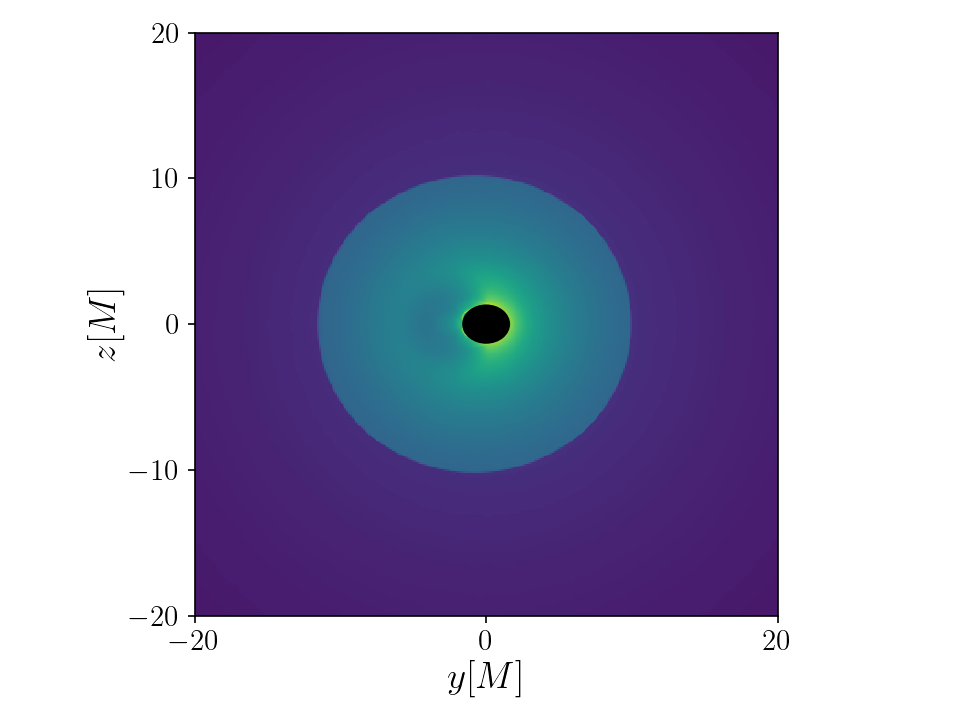}&
  \includegraphics[width=0.16\linewidth,trim={1.4cm 0 2.5cm 0},clip]{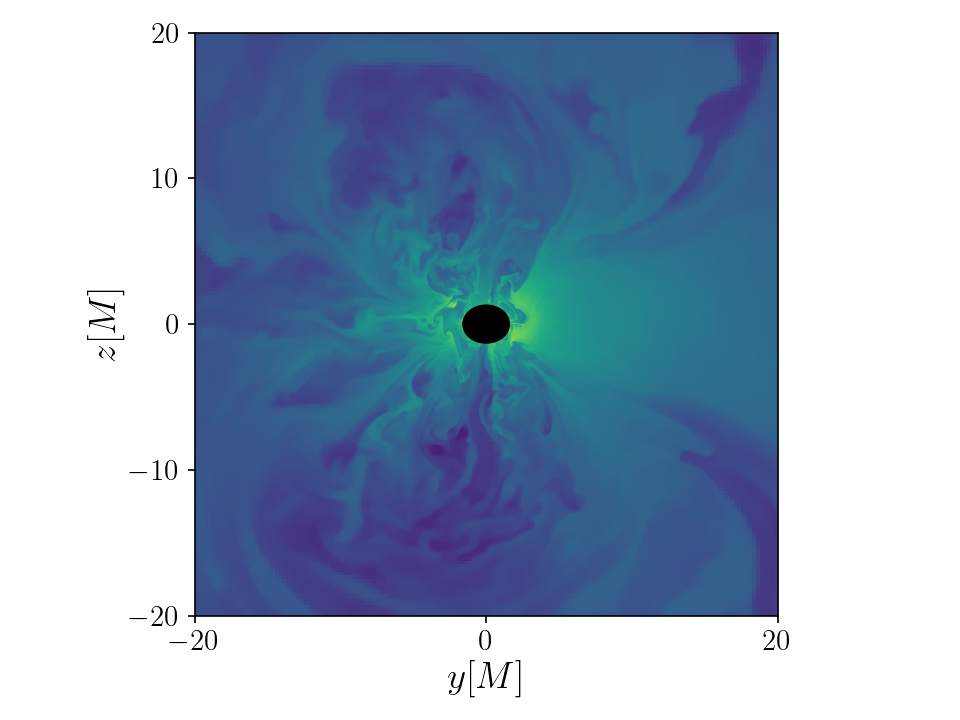}&
  \includegraphics[width=0.16\linewidth,trim={1.4cm 0 2.5cm 0},clip]{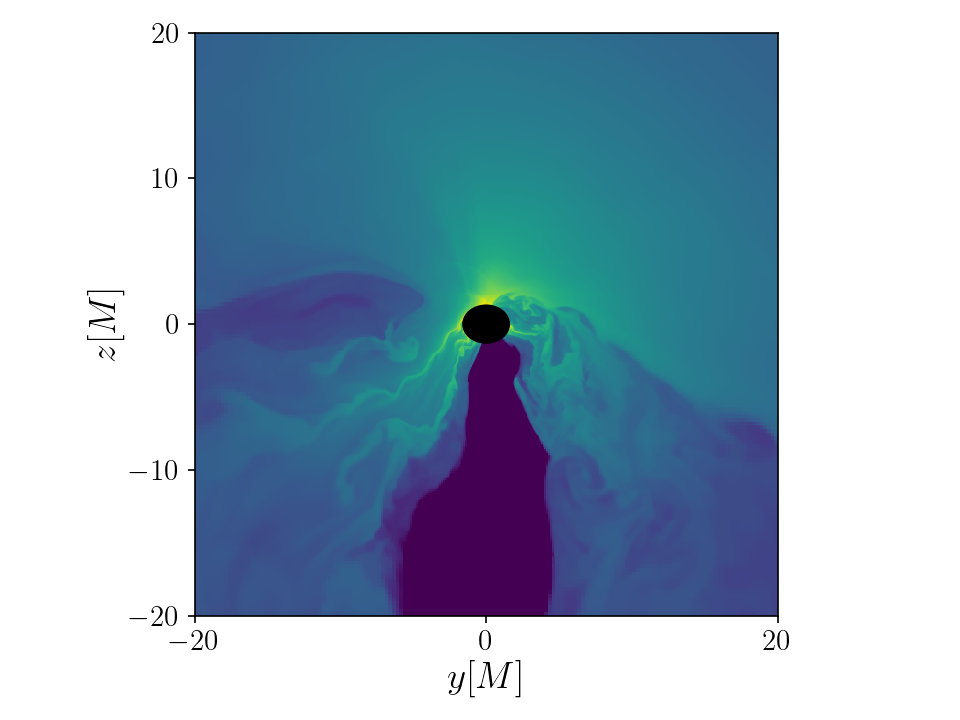}&
  \includegraphics[width=0.16\linewidth,trim={1.4cm 0 2.5cm 0},clip]{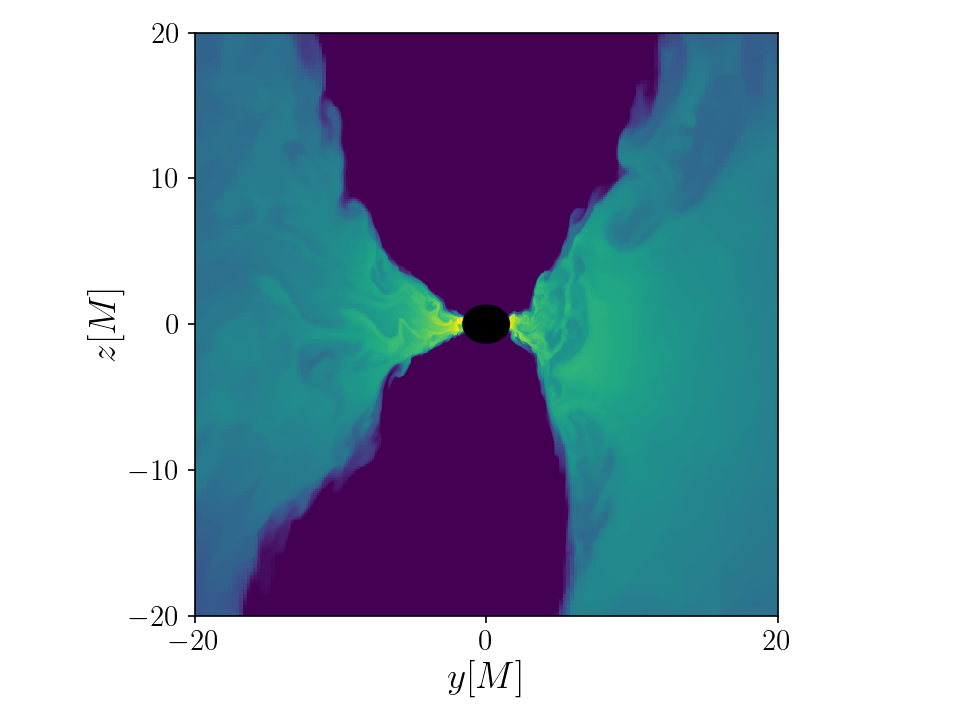}&
  \includegraphics[width=0.16\linewidth,trim={1.4cm 0 2.5cm 0},clip]{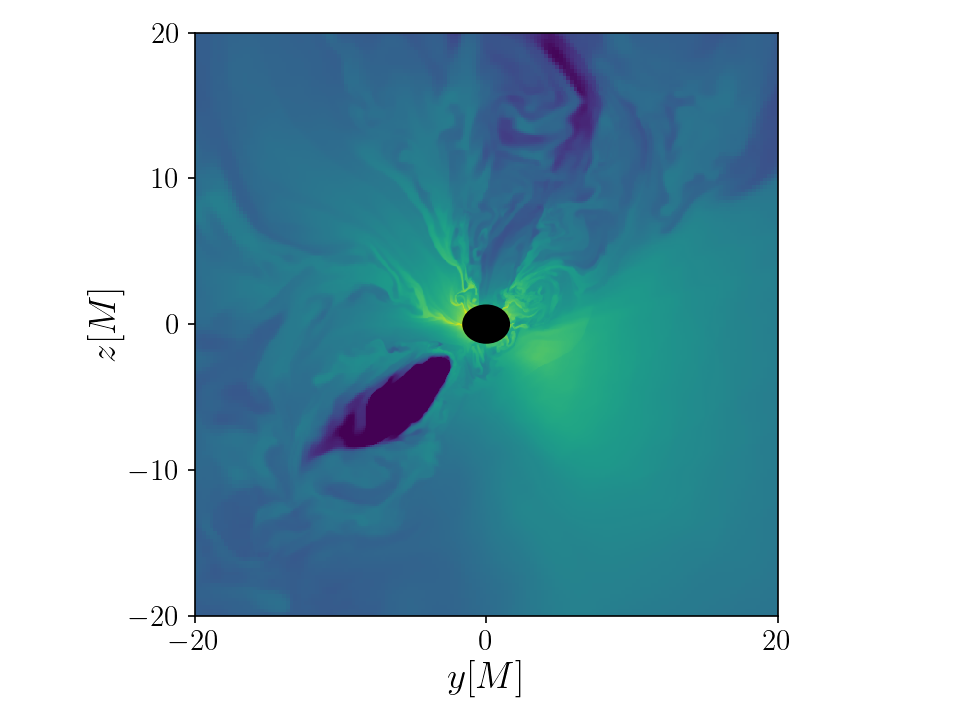}&
  \includegraphics[width=0.2\linewidth,trim={0.9cm 0 0 0},clip]{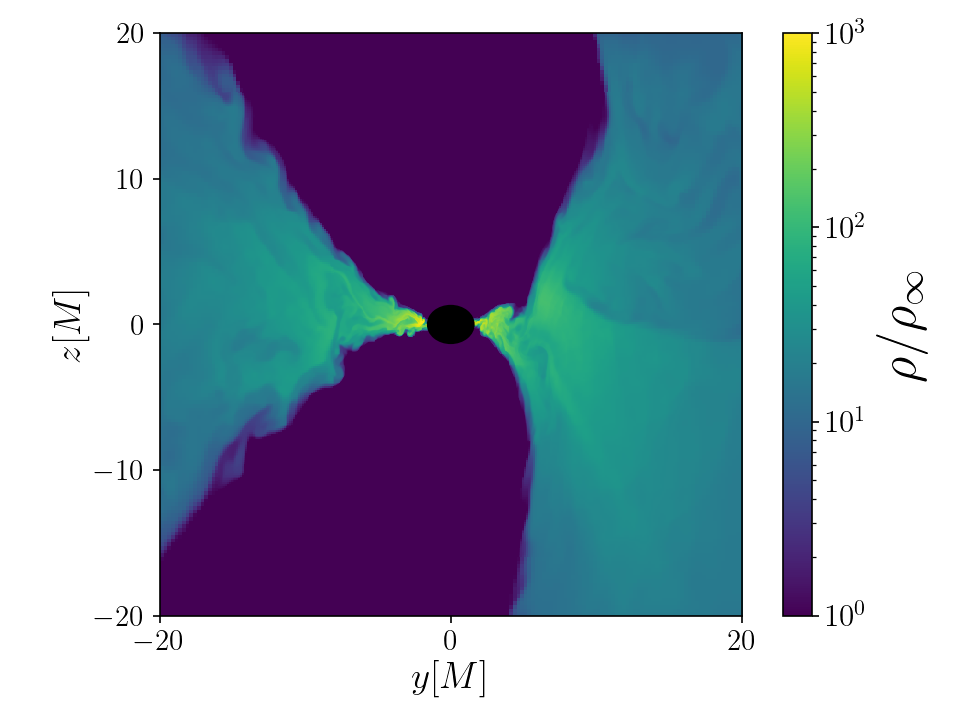}\\
  \includegraphics[width=0.16\linewidth,trim={1.4cm 0 2.5cm 0},clip]{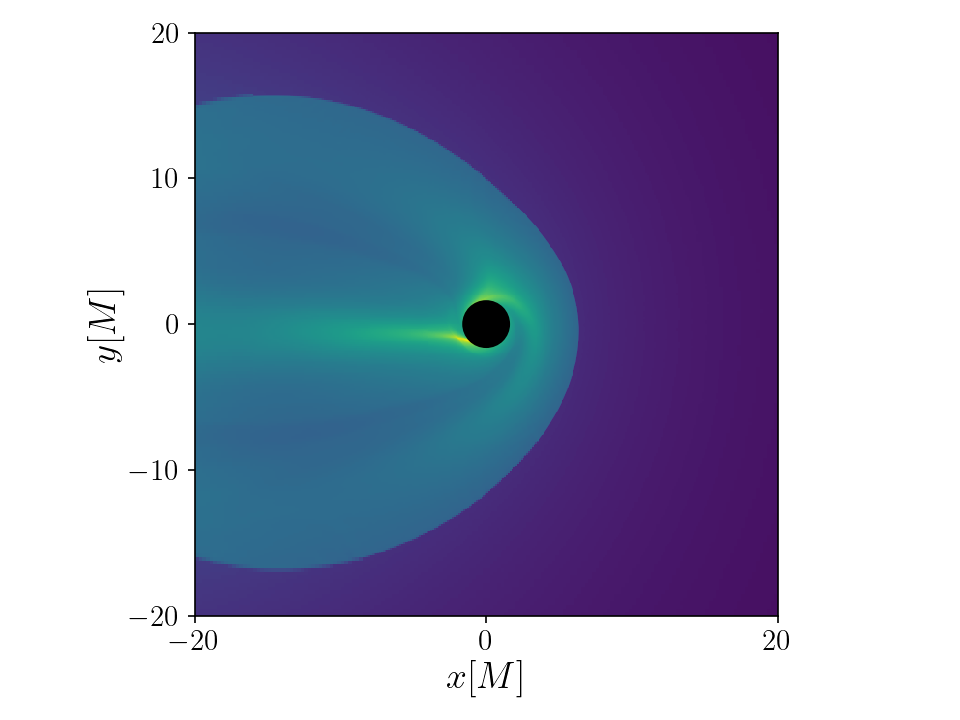}&
  \includegraphics[width=0.16\linewidth,trim={1.4cm 0 2.5cm 0},clip]{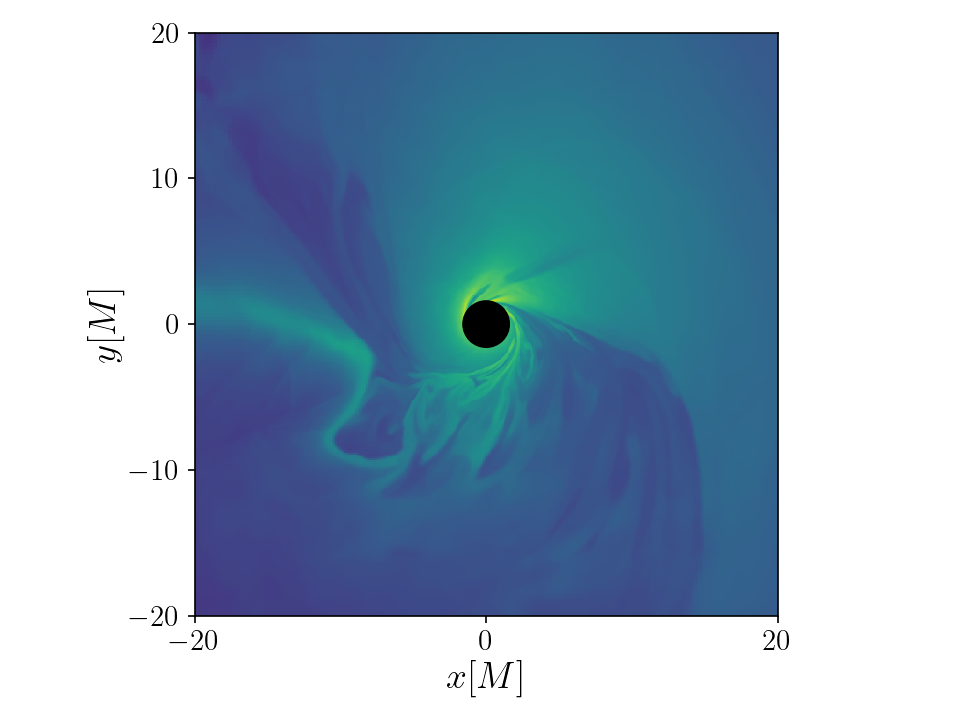}&
  \includegraphics[width=0.16\linewidth,trim={1.4cm 0 2.5cm 0},clip]{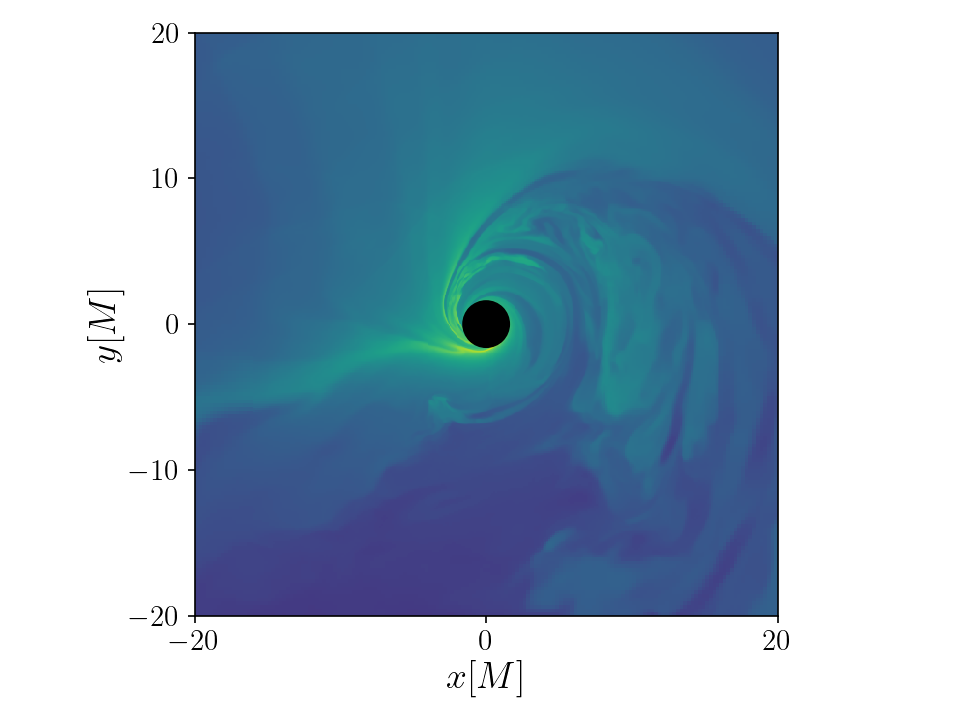}&
  \includegraphics[width=0.16\linewidth,trim={1.4cm 0 2.5cm 0},clip]{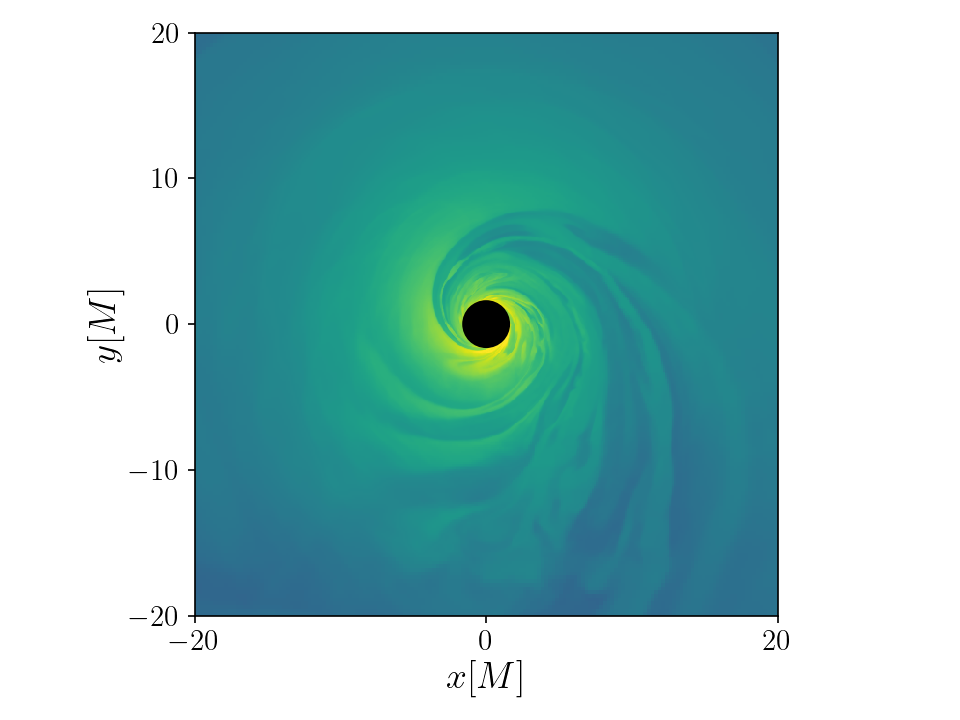}&
  \includegraphics[width=0.16\linewidth,trim={1.4cm 0 2.5cm 0},clip]{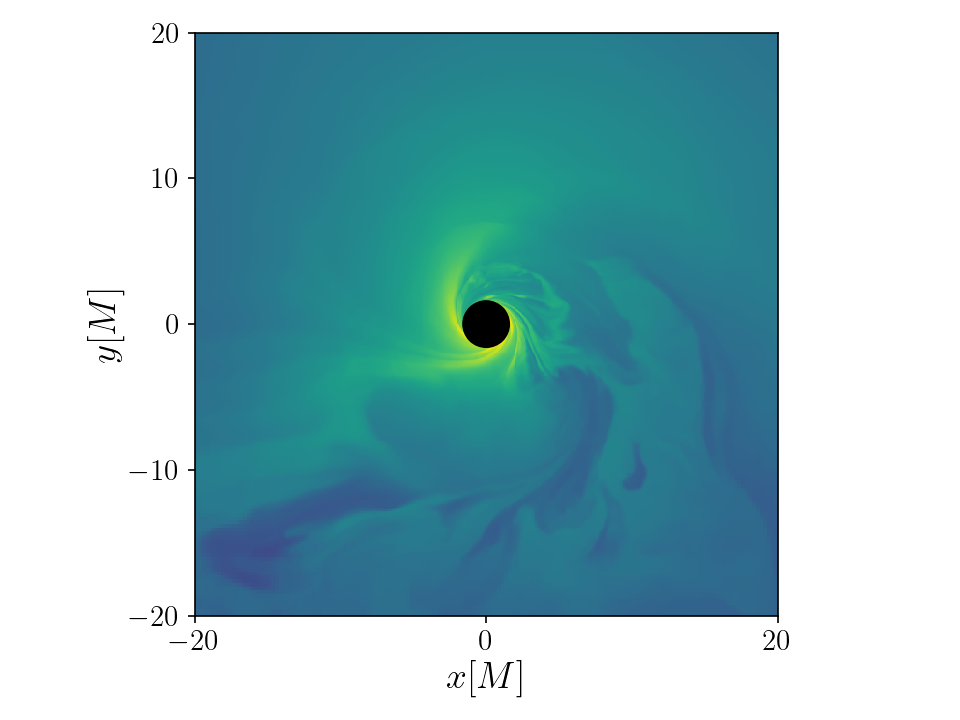}&
  \includegraphics[width=0.2\linewidth,trim={0.9cm 0 0 0},clip]{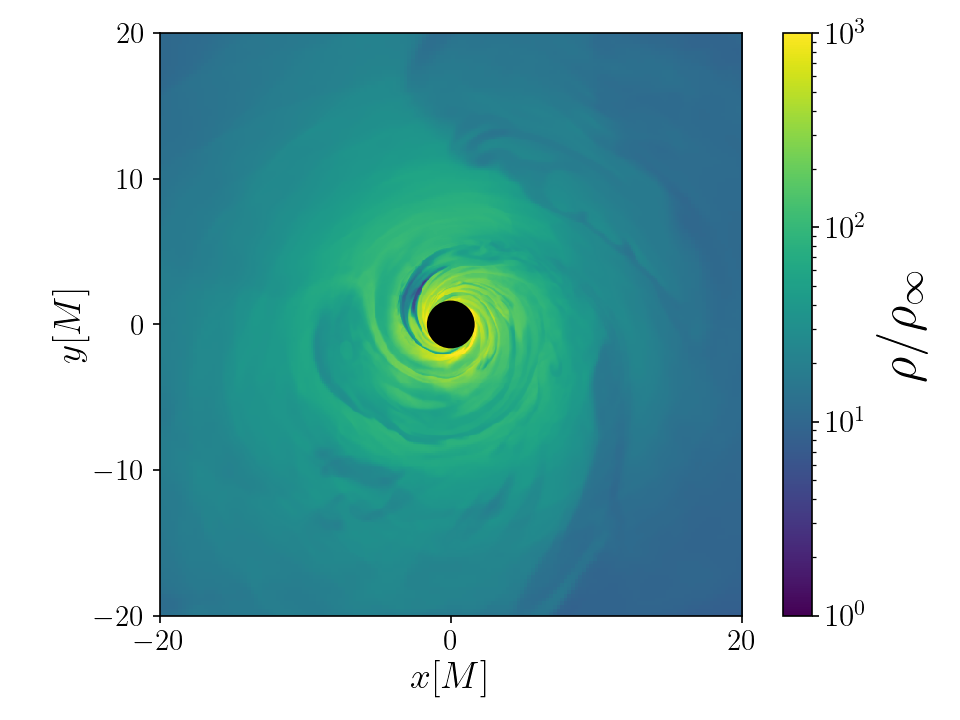}\\
  \includegraphics[width=0.16\linewidth,trim={1.4cm 0 2.5cm 0},clip]{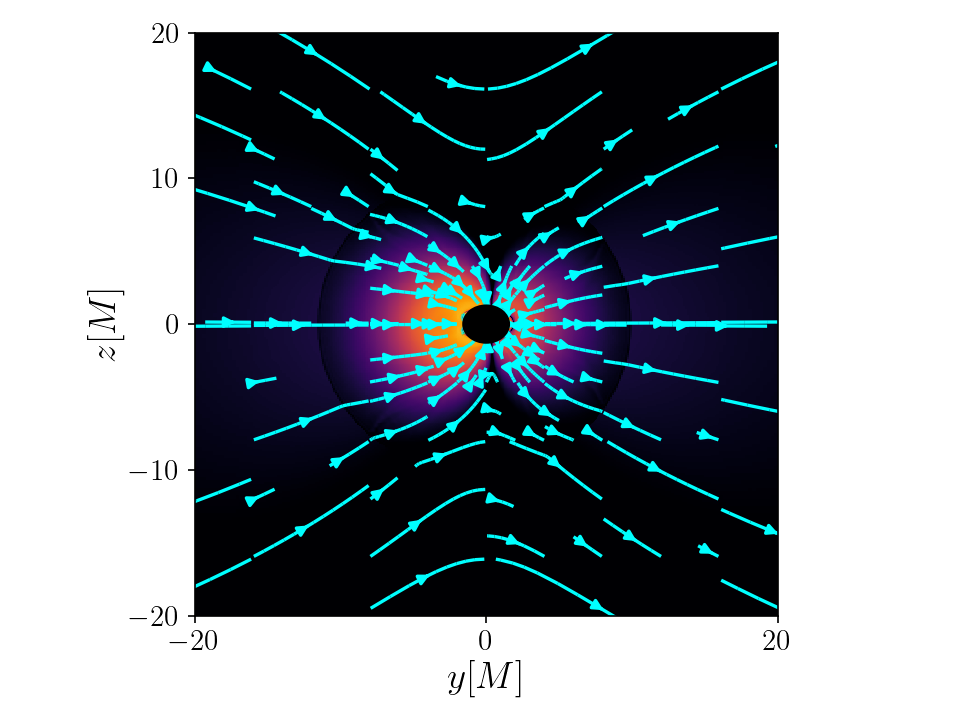}&
  \includegraphics[width=0.16\linewidth,trim={1.4cm 0 2.5cm 0},clip]{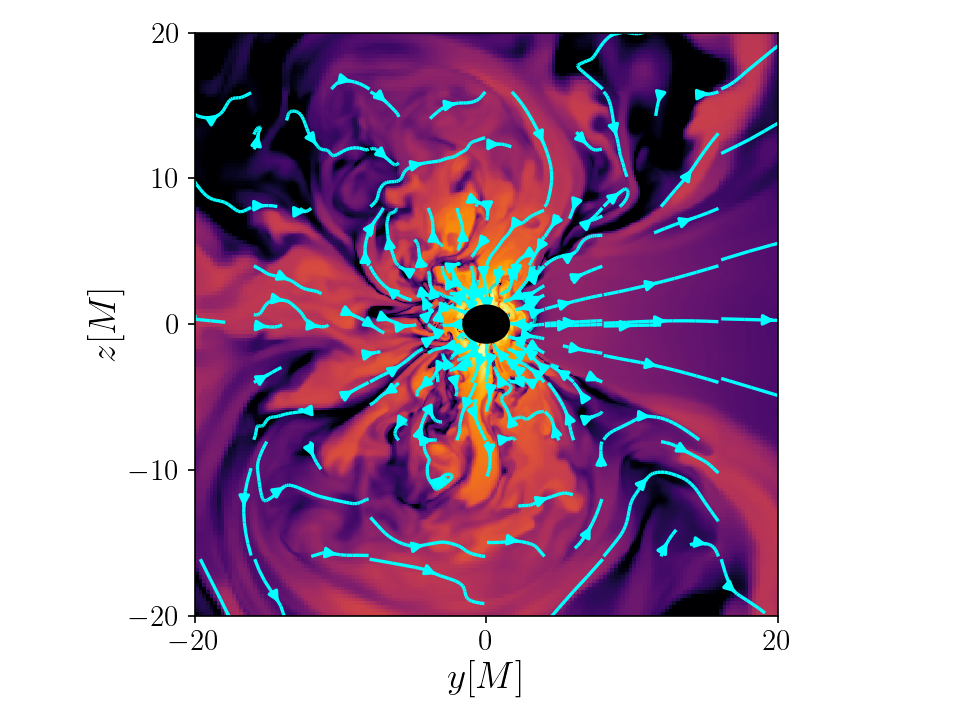}&
  \includegraphics[width=0.16\linewidth,trim={1.4cm 0 2.5cm 0},clip]{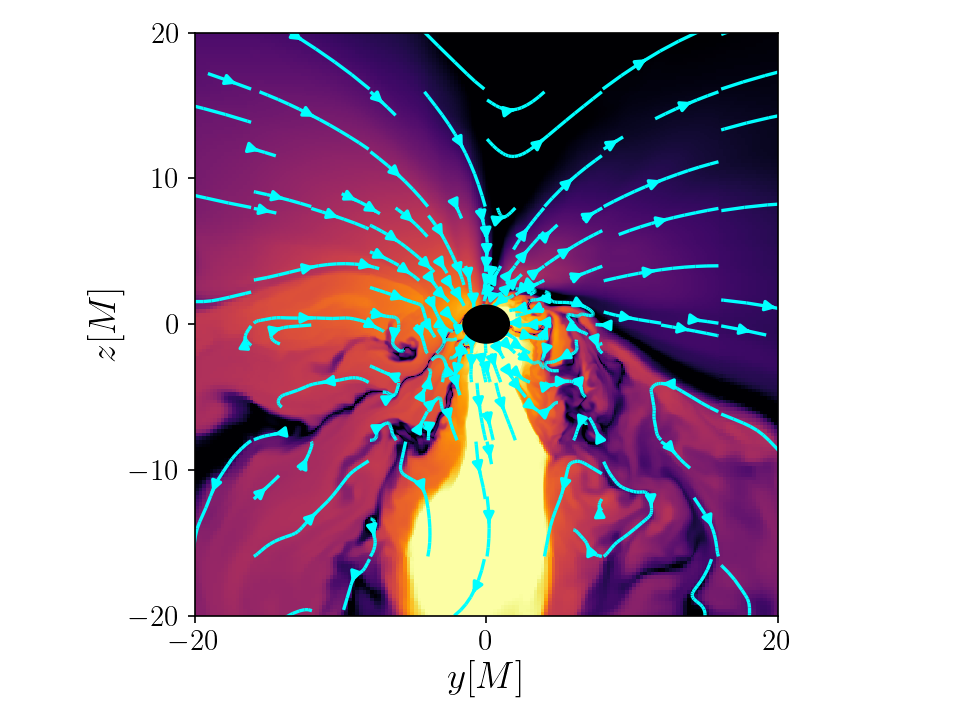}&
  \includegraphics[width=0.16\linewidth,trim={1.4cm 0 2.5cm 0},clip]{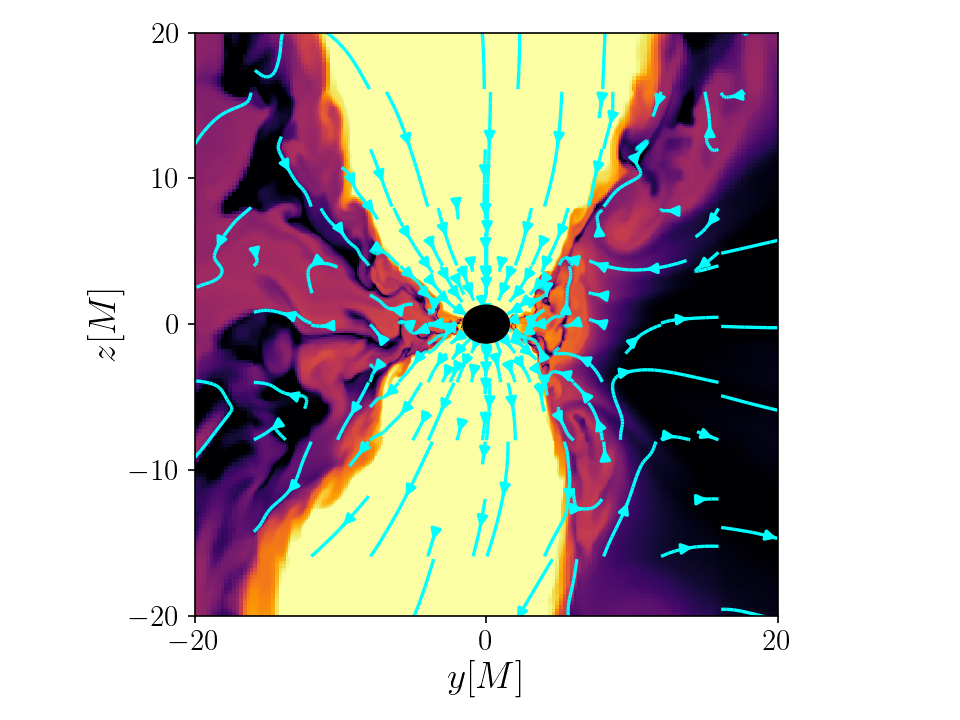}&
  \includegraphics[width=0.16\linewidth,trim={1.4cm 0 2.5cm 0},clip]{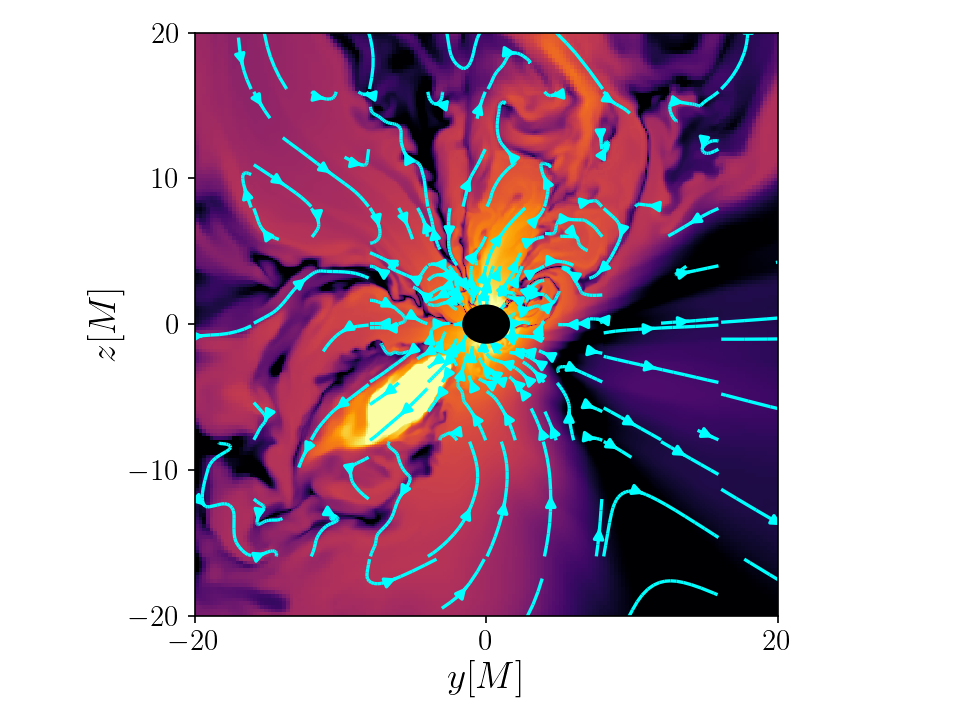}&
  \includegraphics[width=0.205\linewidth,trim={0.5cm 0 0 0},clip]{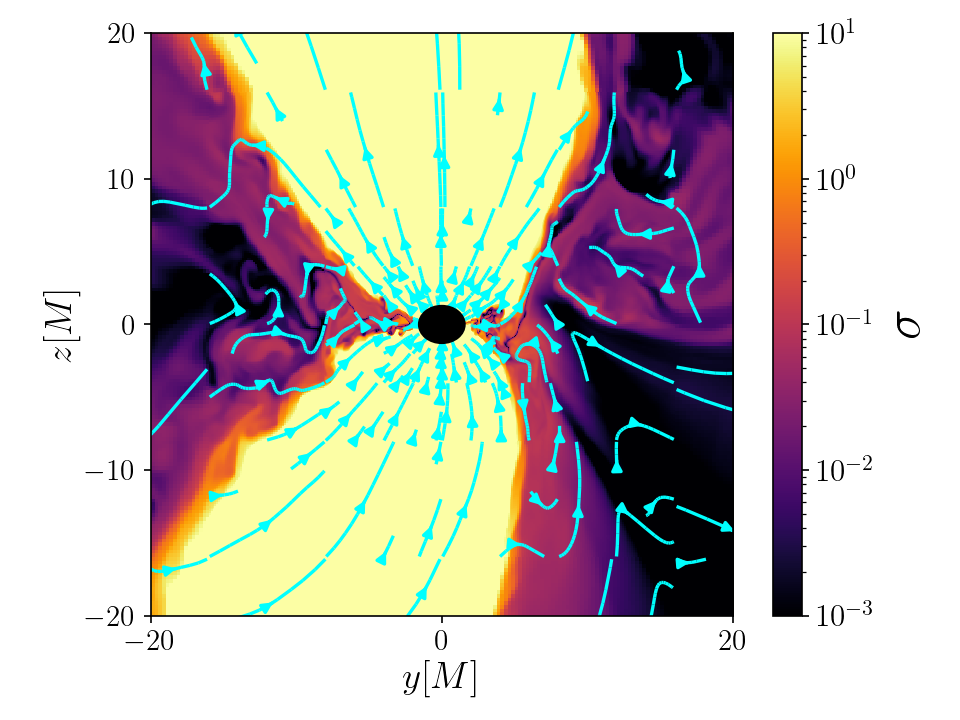}\\
  \includegraphics[width=0.16\linewidth,trim={1.4cm 0 2.5cm 0},clip]{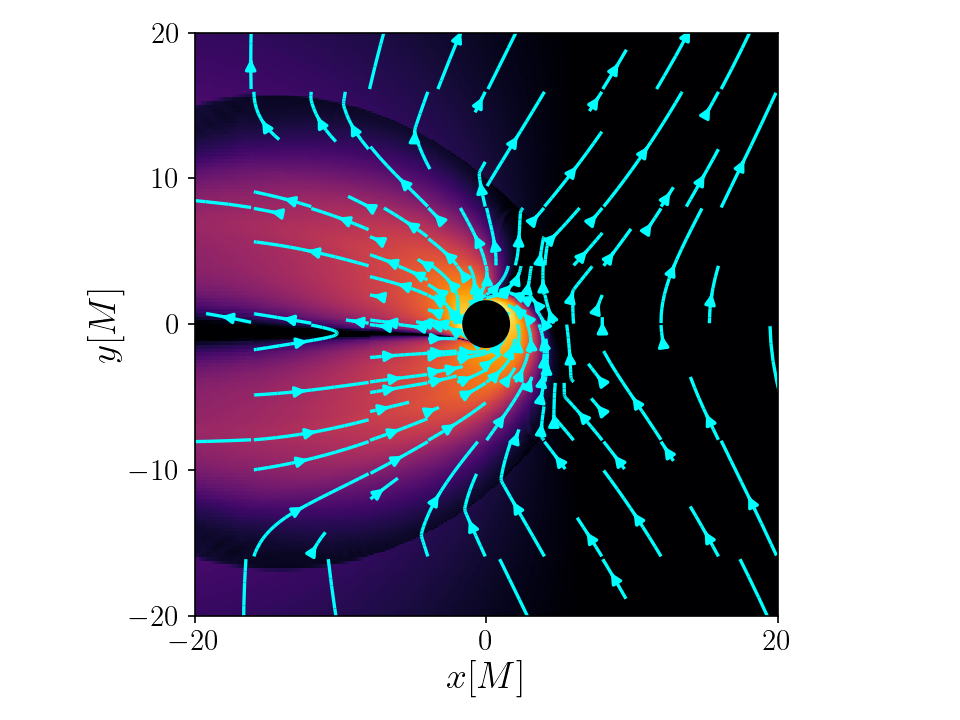}&
  \includegraphics[width=0.16\linewidth,trim={1.4cm 0 2.5cm 0},clip]{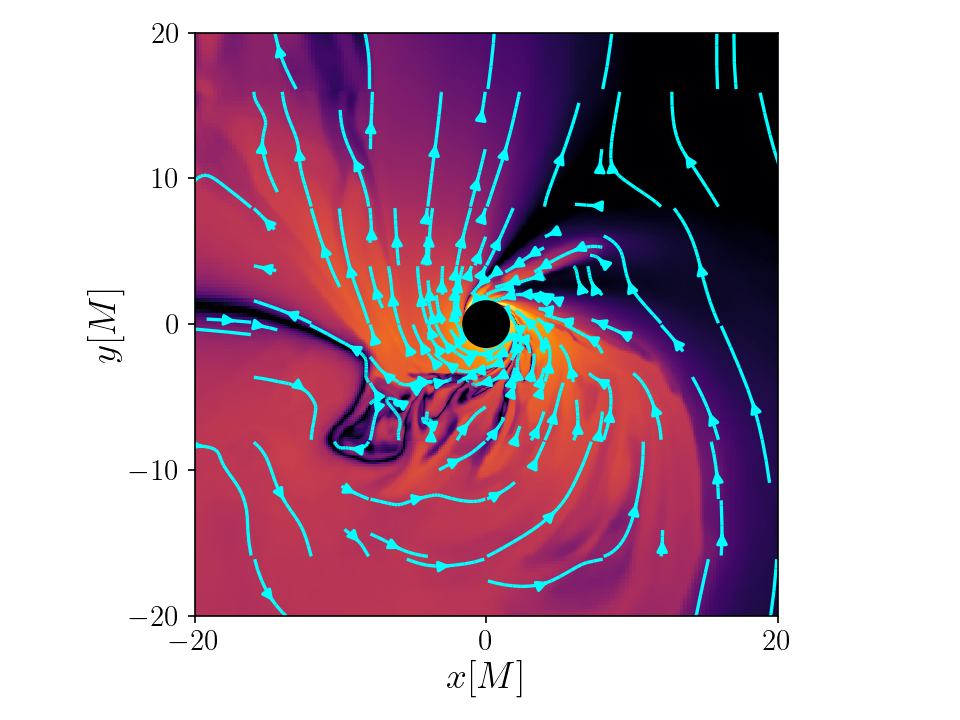}&
  \includegraphics[width=0.16\linewidth,trim={1.4cm 0 2.5cm 0},clip]{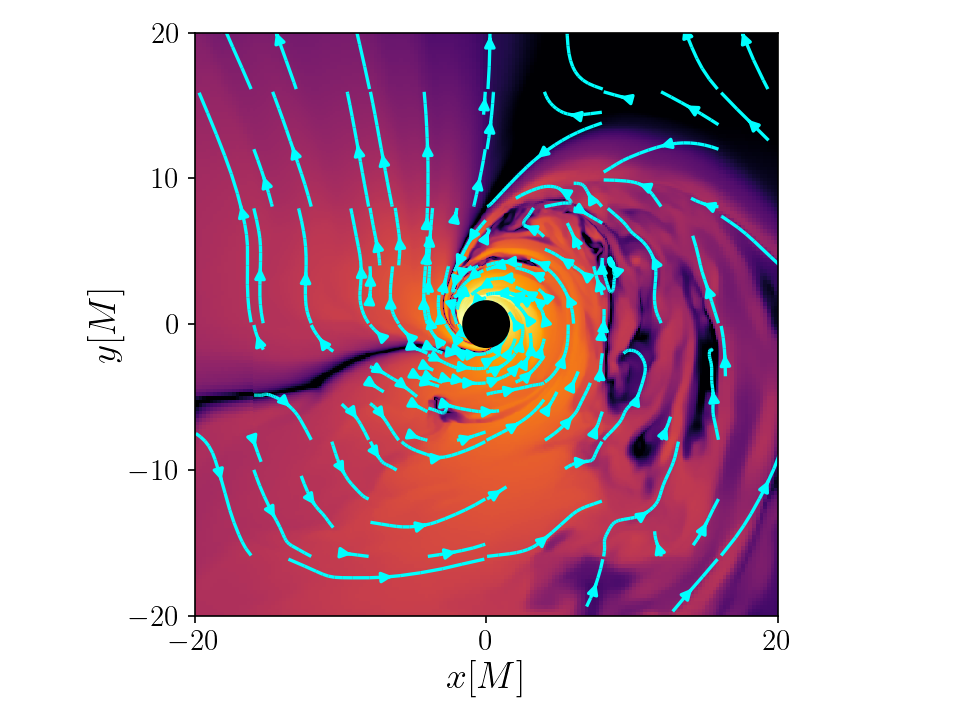}&
  \includegraphics[width=0.16\linewidth,trim={1.4cm 0 2.5cm 0},clip]{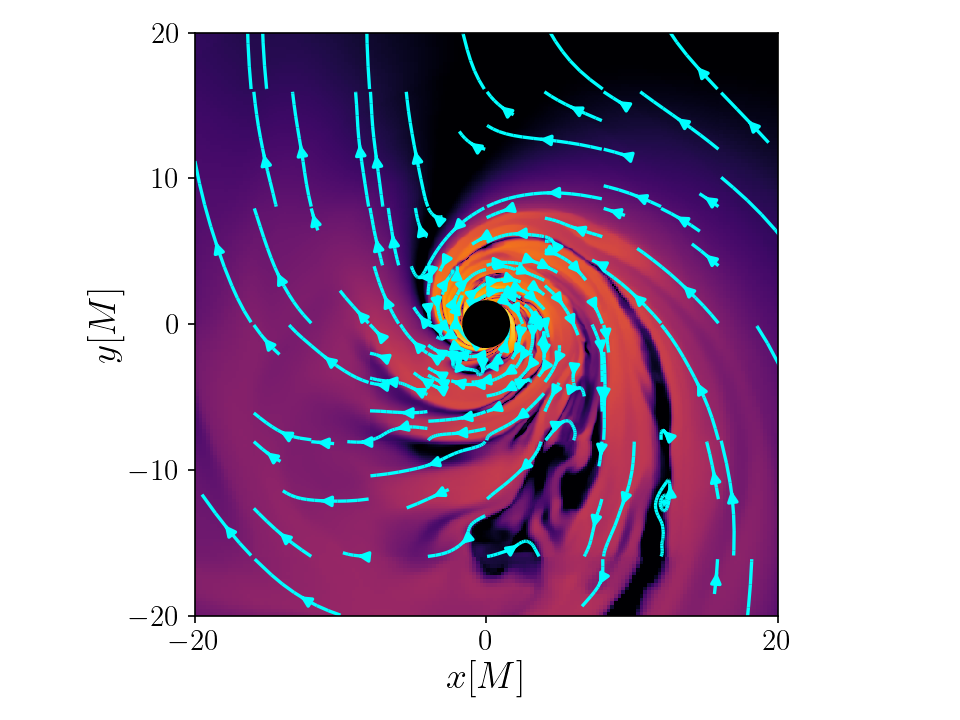}&
  \includegraphics[width=0.16\linewidth,trim={1.4cm 0 2.5cm 0},clip]{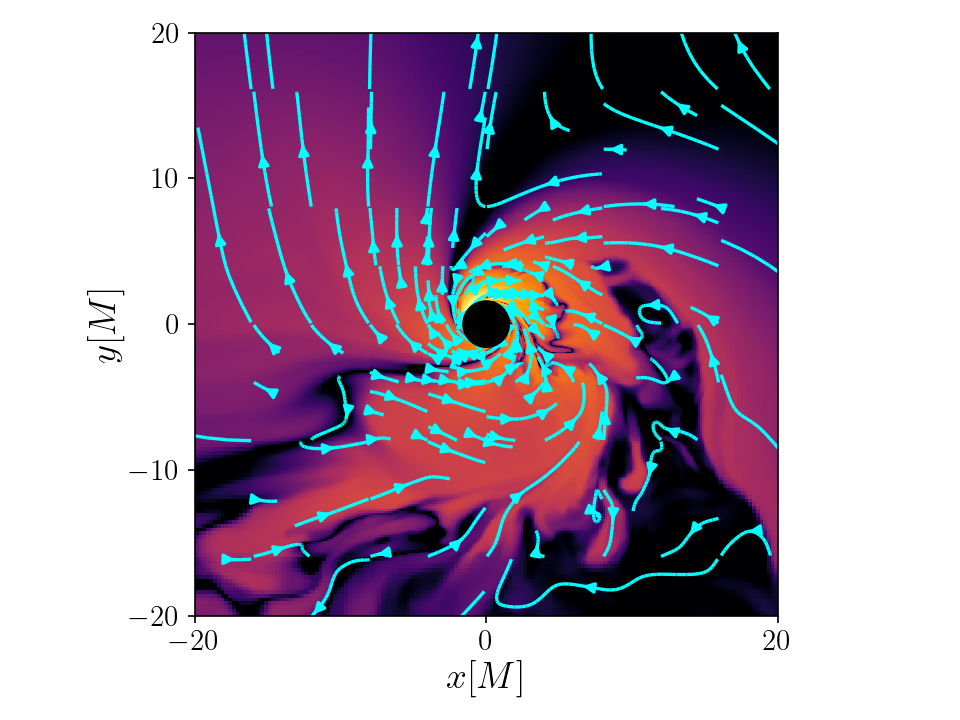}&
  \includegraphics[width=0.205\linewidth,trim={0.5cm 0 0 0},clip]{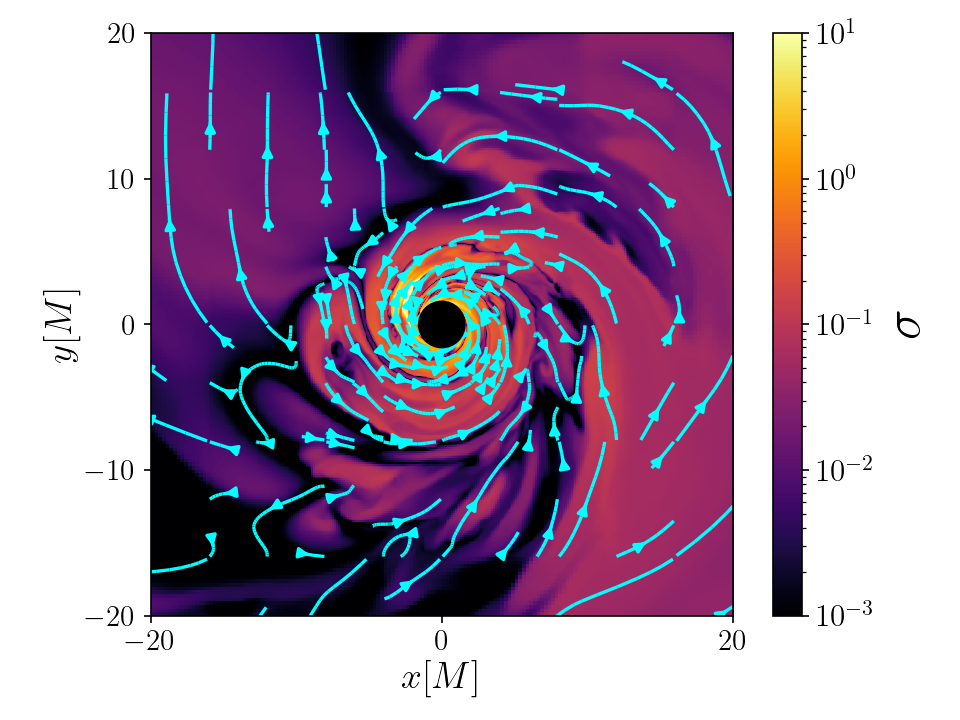}\\
   \includegraphics[width=0.16\linewidth,trim={1.4cm 0 2.5cm 0},clip]{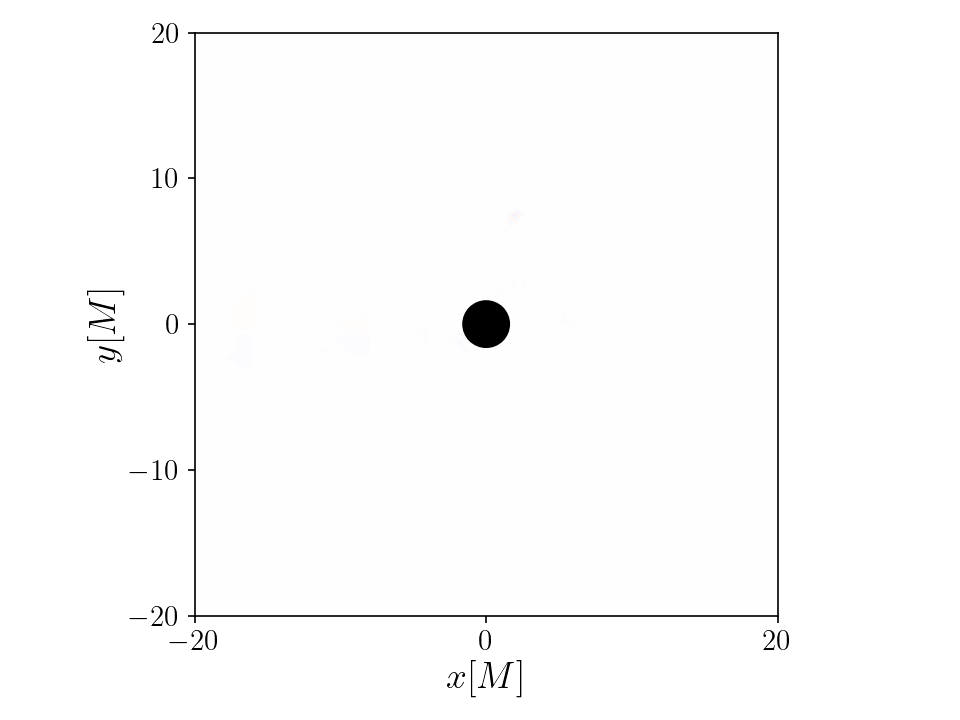}&
  \includegraphics[width=0.16\linewidth,trim={1.4cm 0 2.5cm 0},clip]{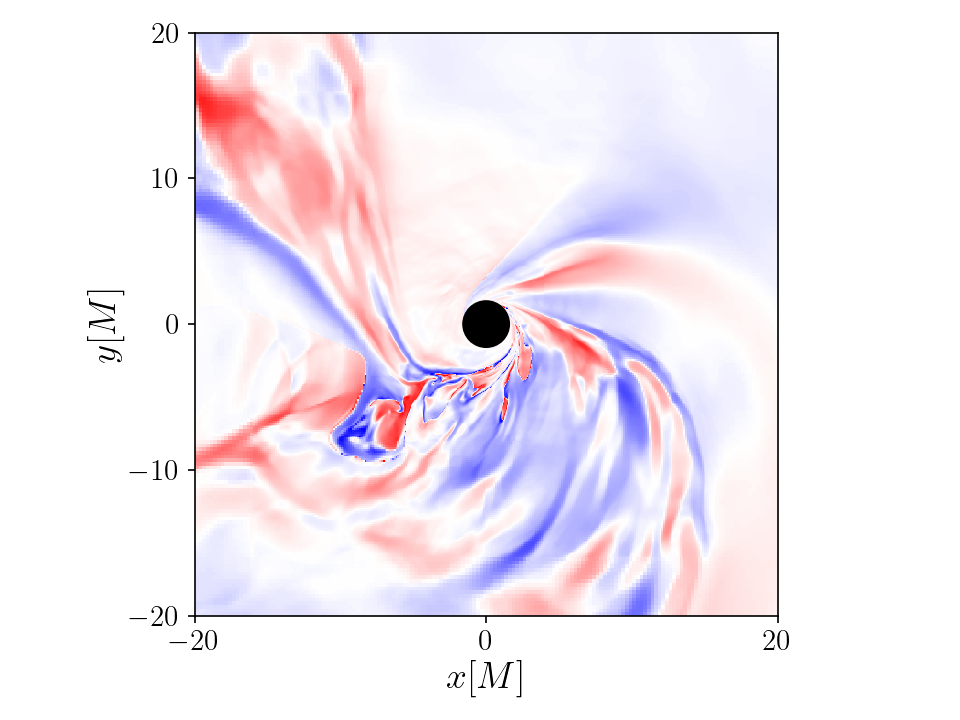}&
  \includegraphics[width=0.16\linewidth,trim={1.4cm 0 2.5cm 0},clip]{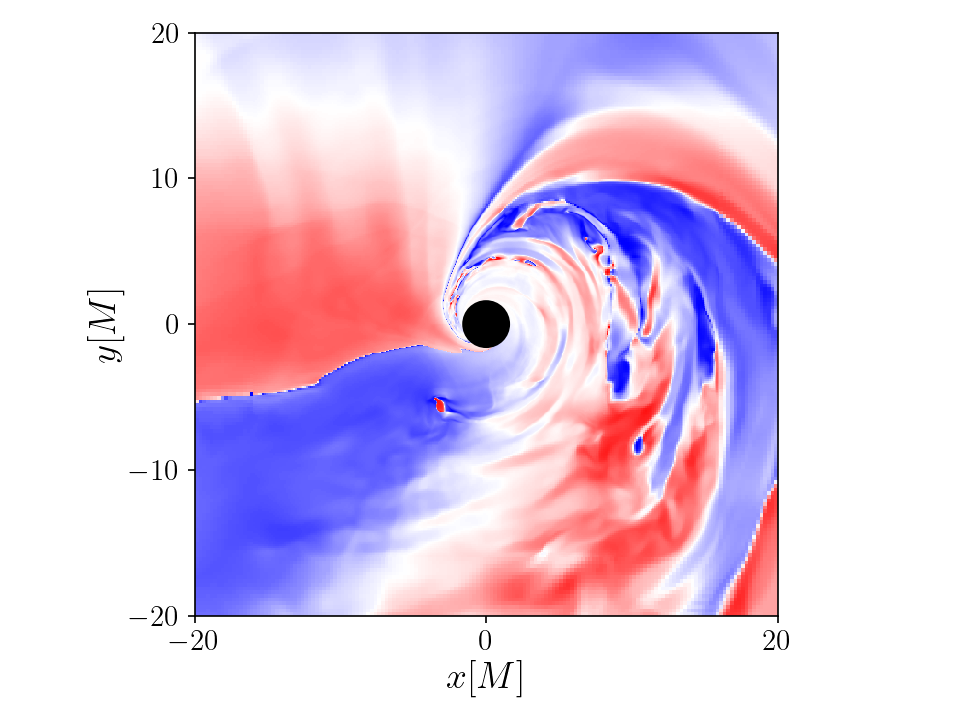}&
  \includegraphics[width=0.16\linewidth,trim={1.4cm 0 2.5cm 0},clip]{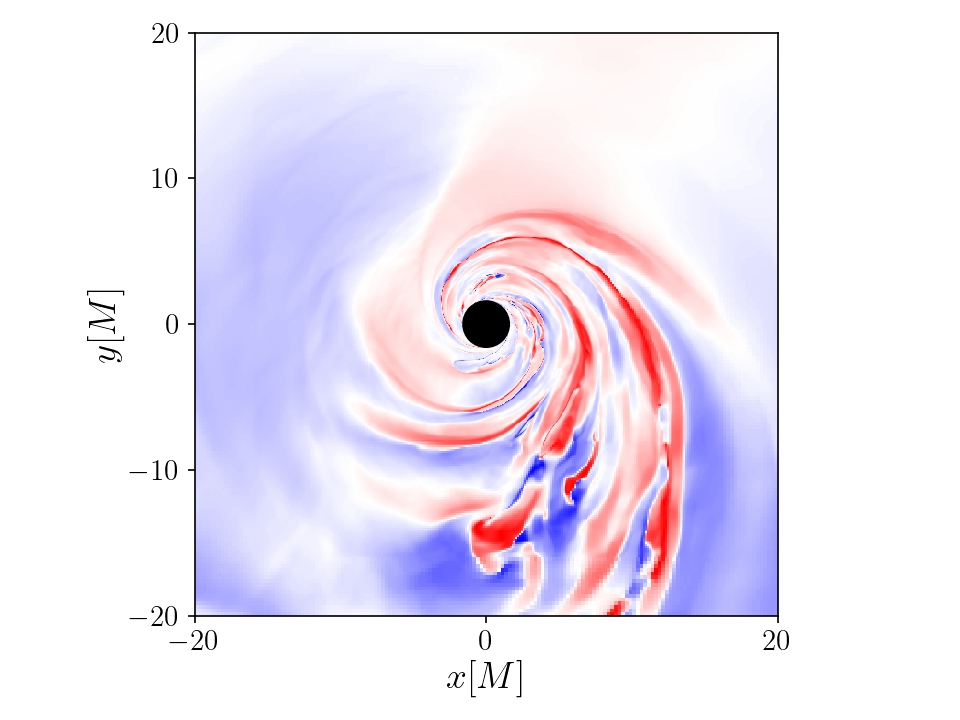}&
  \includegraphics[width=0.16\linewidth,trim={1.4cm 0 2.5cm 0},clip]{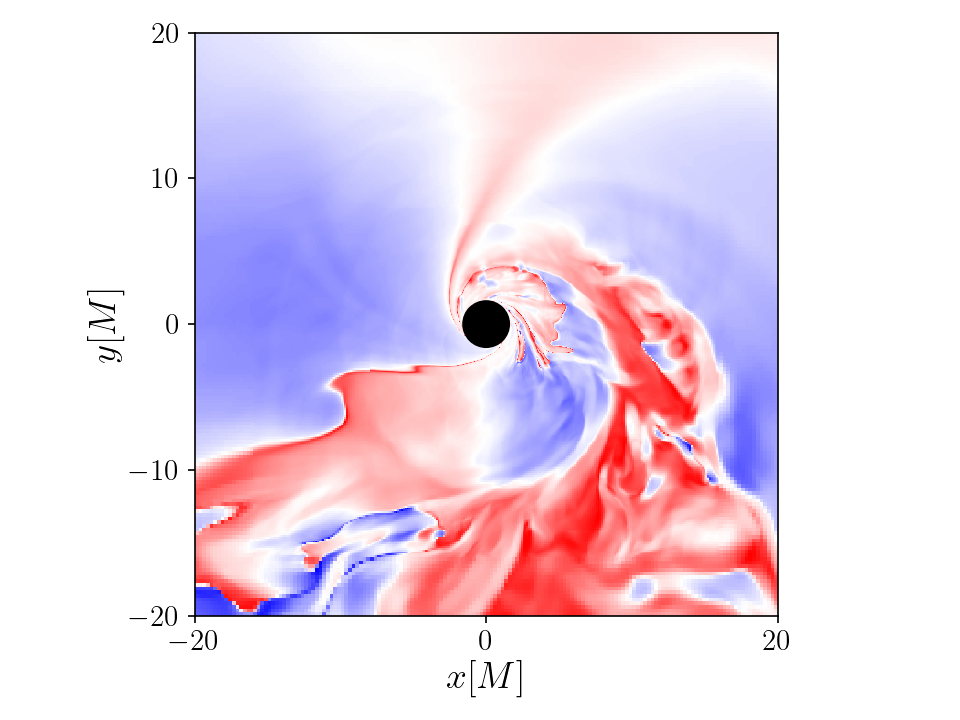}&
  \includegraphics[width=0.205\linewidth,trim={0.3cm 0 0 0},clip]{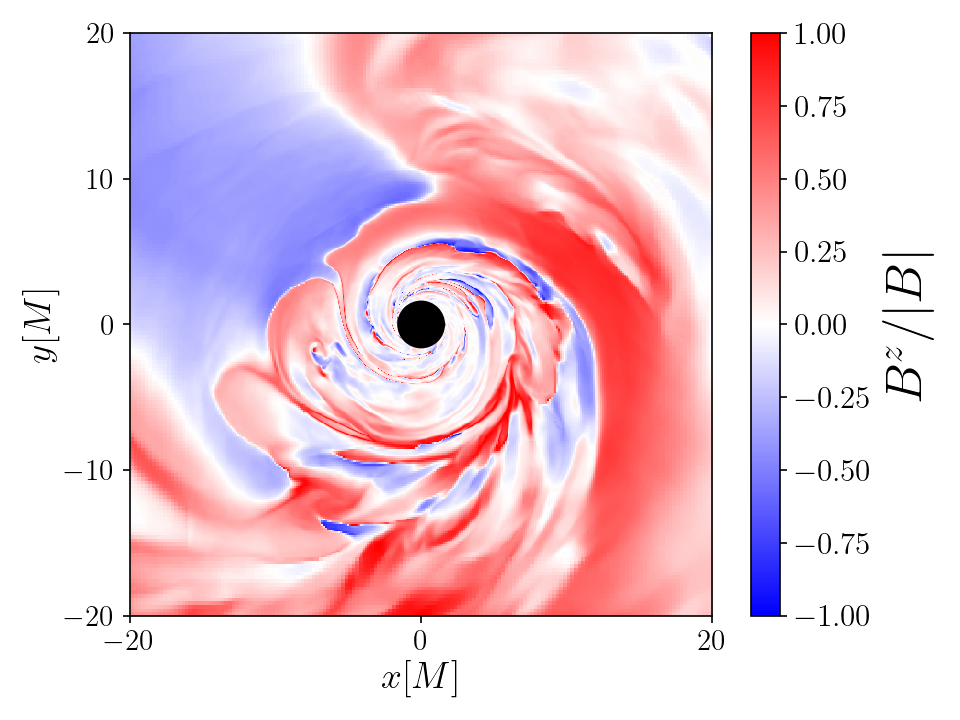}\\
\end{tabular}
\caption{From top to bottom, the panels show normalized gas density, cold magnetization parameter and vertical magnetic field at initial
(first three columns) and late (last three columns) evolutionary stages. The panels with gas magnetization also show the shape of the
magnetic field lines. Bottom panels show the vertical magnetic field component
normalized by the total magnetic field strength ($B^{\rm z}/|B|$).}\label{fig:app1}
\end{figure*}

\begin{figure*}
\includegraphics[width=0.45\linewidth]{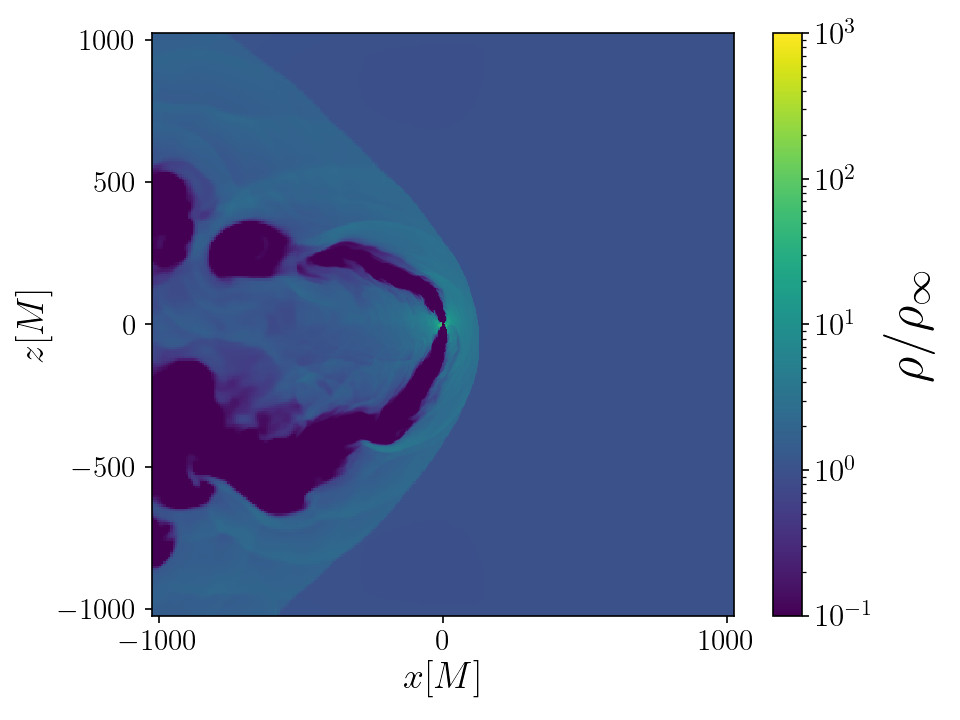}
\includegraphics[width=0.45\linewidth]{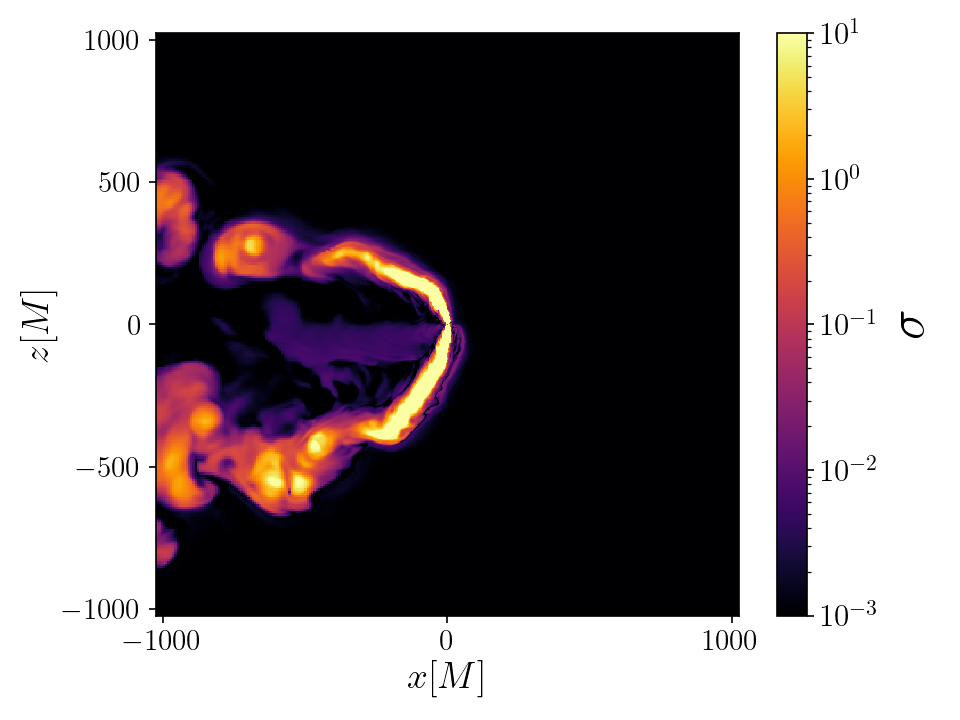}\\
\includegraphics[width=0.45\linewidth]{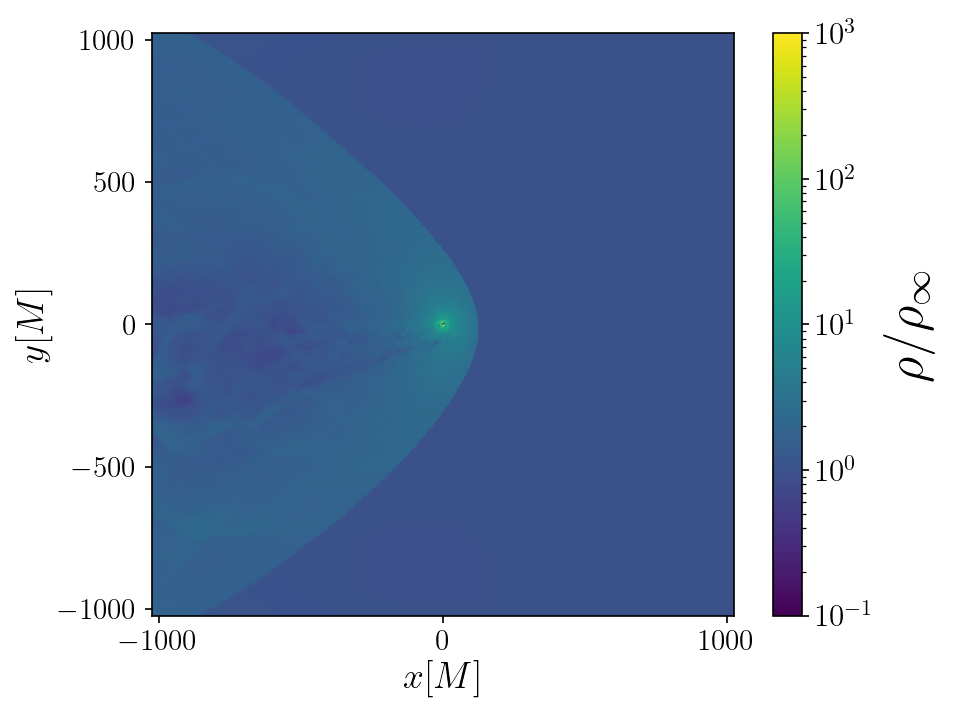}
\includegraphics[width=0.45\linewidth]{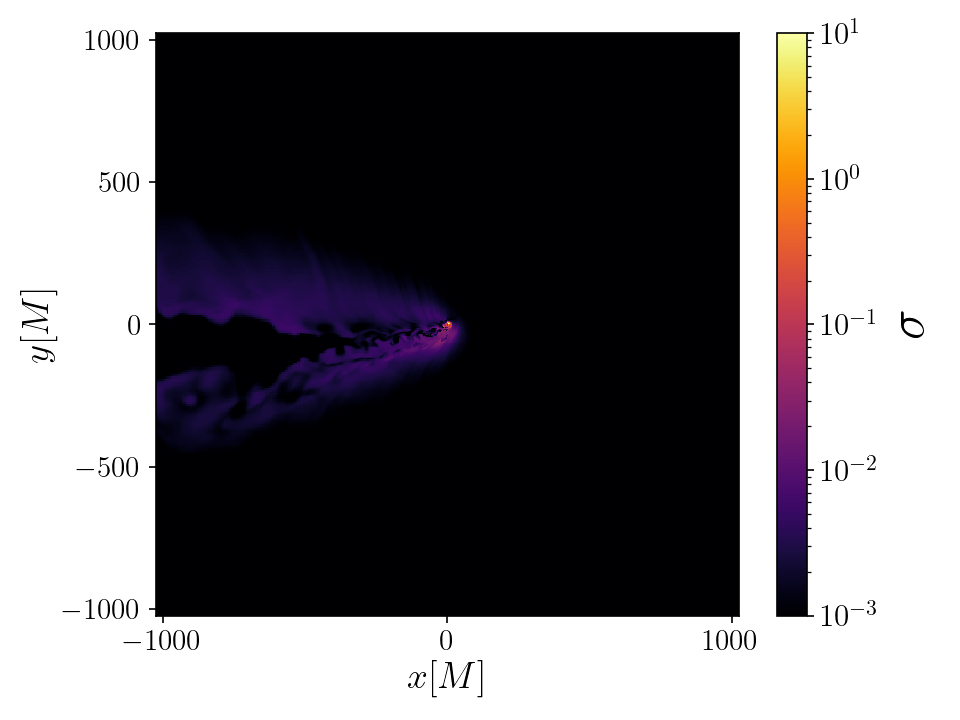}
\caption{Snapshot of density and the cold magnetization parameter at 25,000M on larger scales (content of the entire computational domain).}\label{fig:app3}
\end{figure*}

Here we present a few more figures supporting statements made in the main text
of the article. Similar figures were previously presented in \citet{kim:2025}
hence we do not show them in the main text here.
Figure~\ref{fig:app1} shows the evolution of the inner BHL accretion flow at early
and at late evolutionary stages. Figure~\ref{fig:app2} shows the evolution of a flux
eruption around $t=25,000M$. Figure~\ref{fig:app3} shows the accretion flow on
large scales.

\newcommand\x{0.25}
\begin{figure*}
\def\arraystretch{0.0}
\centering
\setlength{\tabcolsep}{0.0pt}
\begin{tabular}{ccccc}
 $24,800M$ & $24,900M$  &$25,000M$& $25,100M$ & $25,200M$\\
\includegraphics[width=0.2\linewidth,trim={\x cm \x cm \x cm
    \x cm},clip]{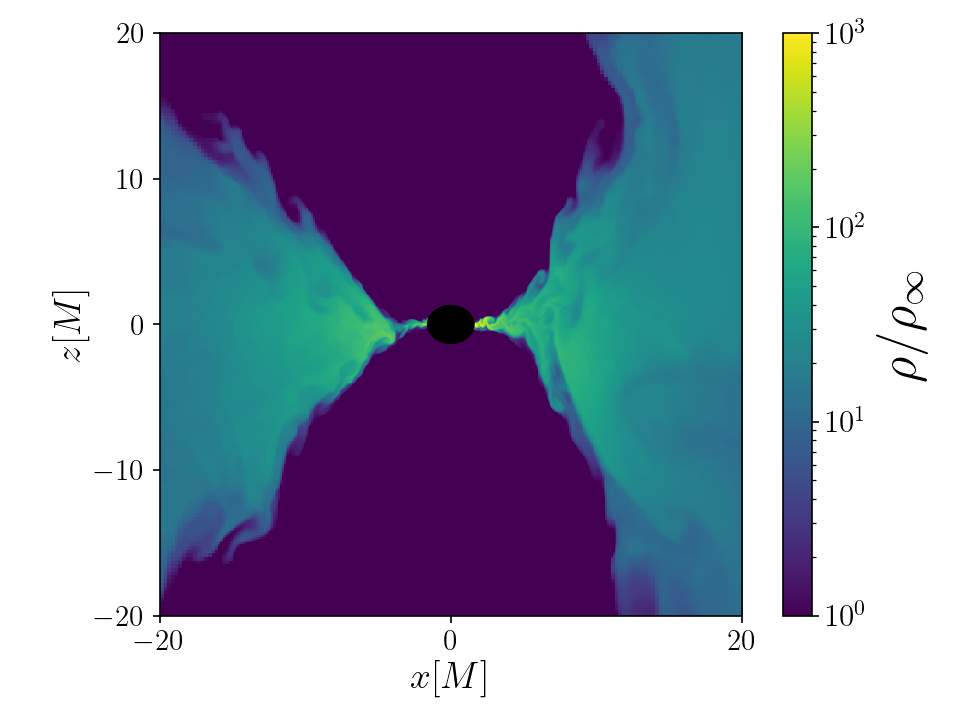}&
\includegraphics[width=0.2\linewidth,trim={\x cm \x cm \x cm
    \x cm},clip]{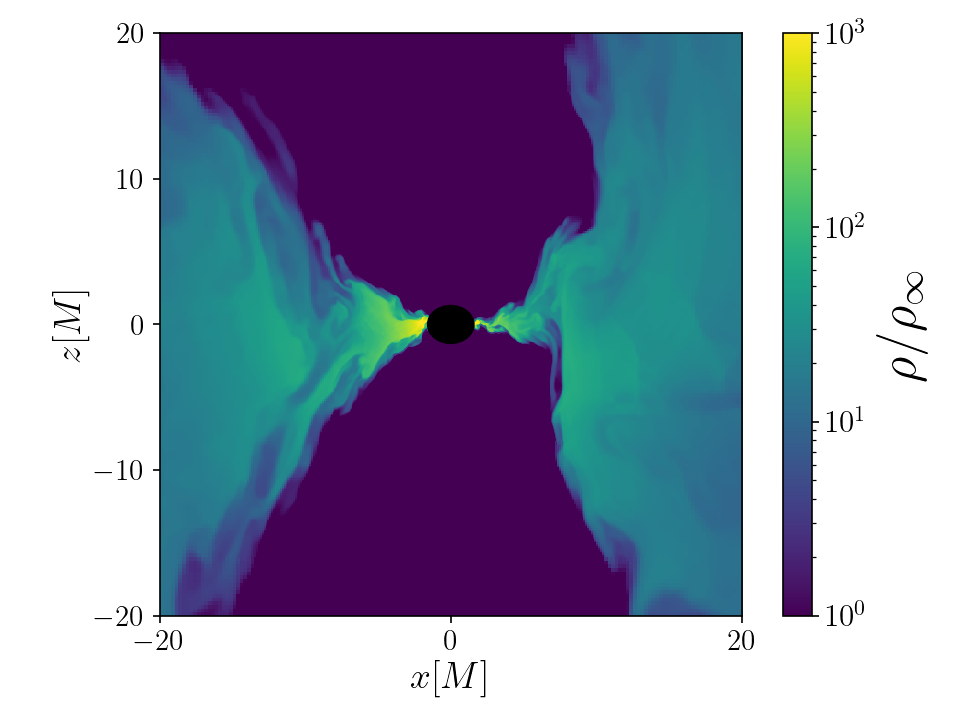}&
\includegraphics[width=0.2\linewidth,trim={\x cm \x cm \x cm
    \x cm},clip]{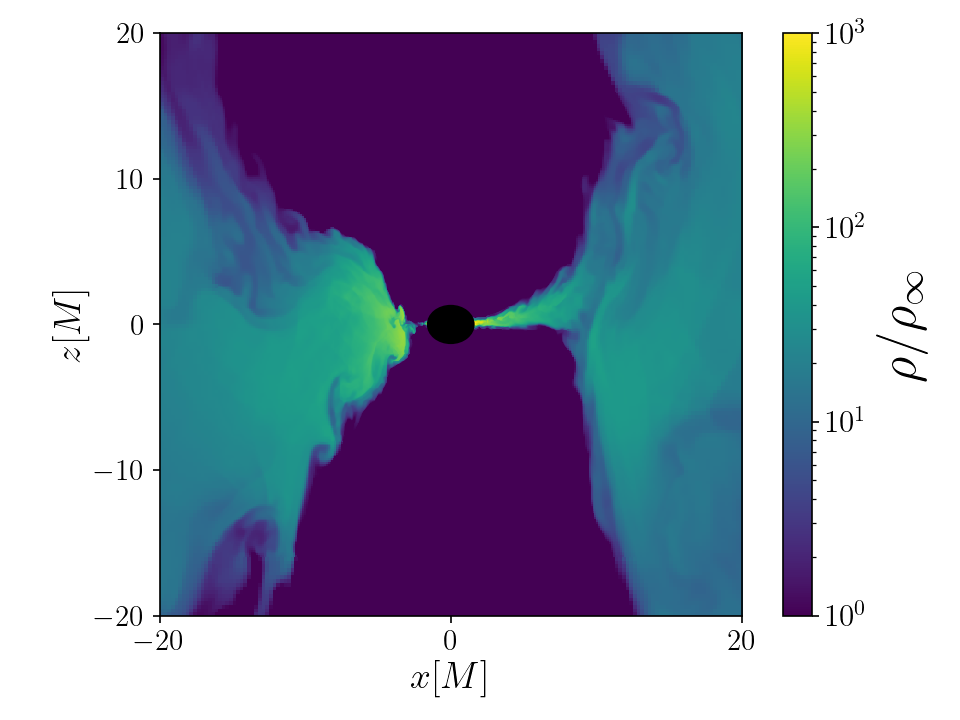}&
\includegraphics[width=0.2\linewidth,trim={\x cm \x cm \x cm
    \x cm},clip]{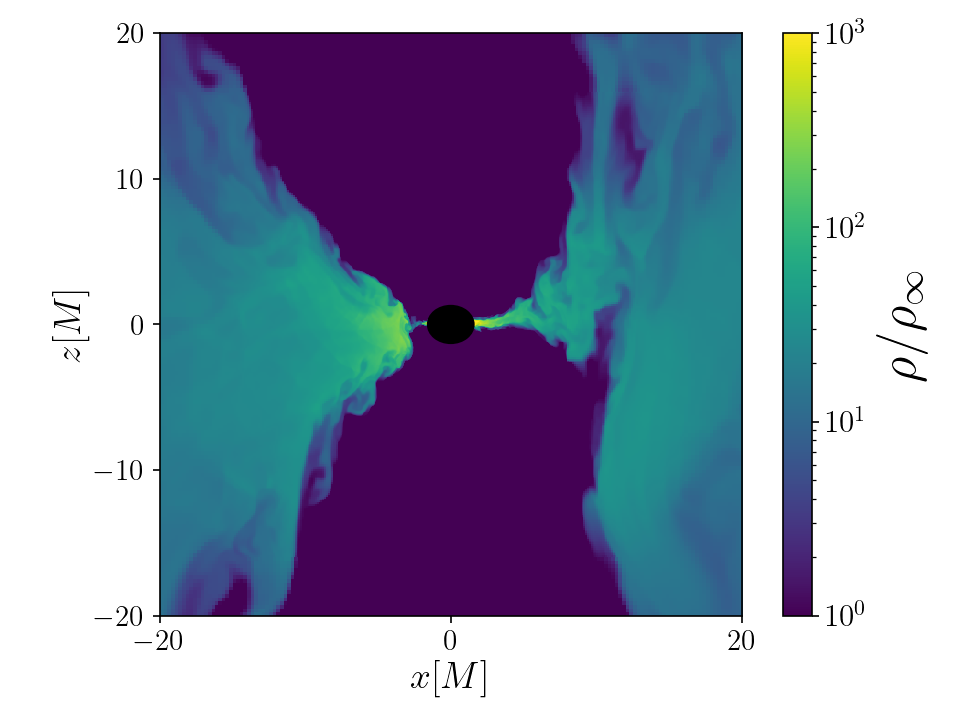}&
\includegraphics[width=0.2\linewidth,trim={\x cm \x cm \x cm
    \x cm},clip]{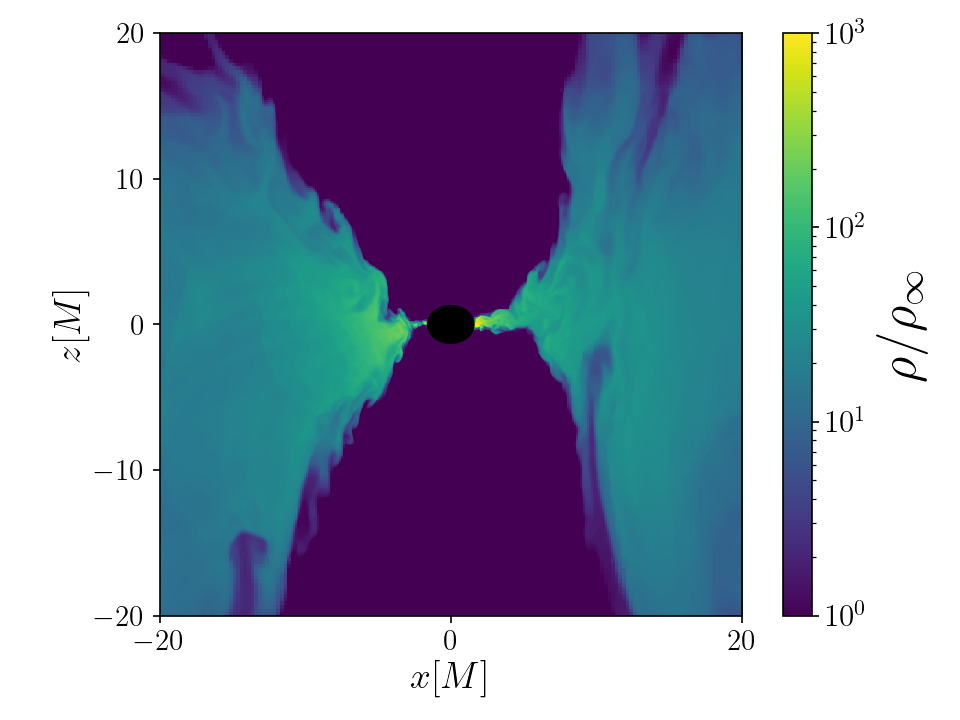}\\
  \includegraphics[width=0.2\linewidth,trim={\x cm \x cm \x cm
    \x cm},clip]{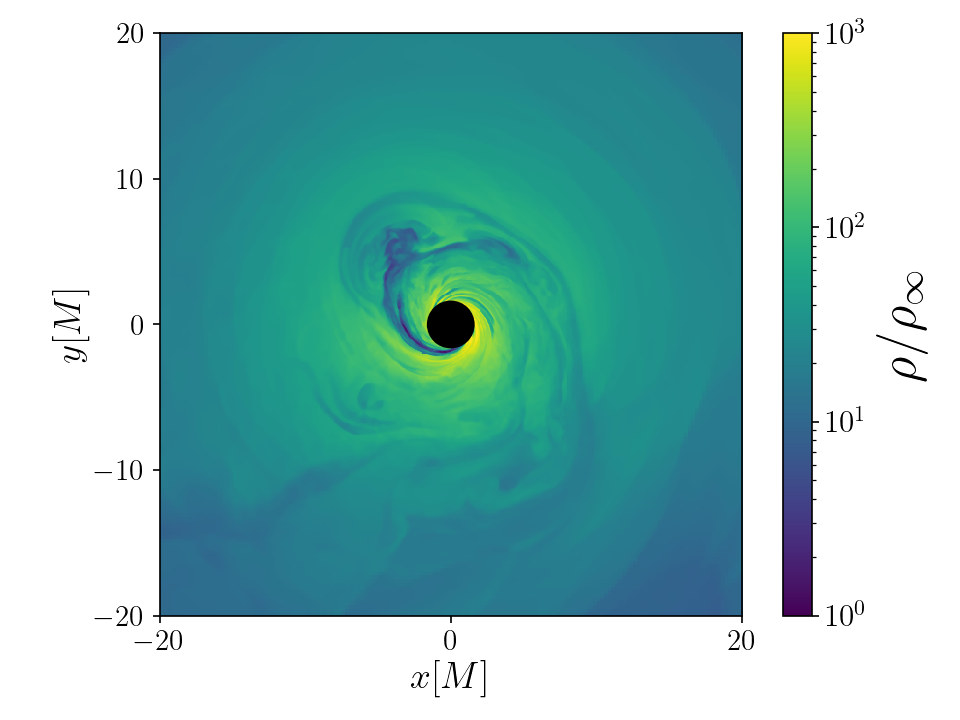} &
\includegraphics[width=0.2\linewidth,trim={\x cm \x cm \x cm
    \x cm},clip]{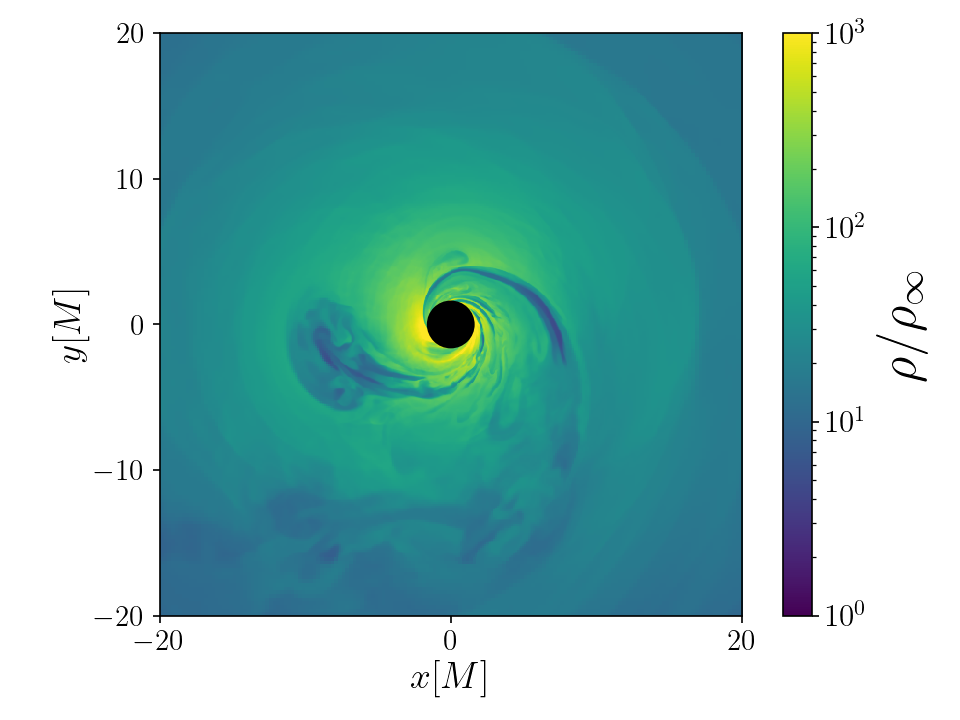} &
\includegraphics[width=0.2\linewidth,trim={\x cm \x cm \x cm
    \x cm},clip]{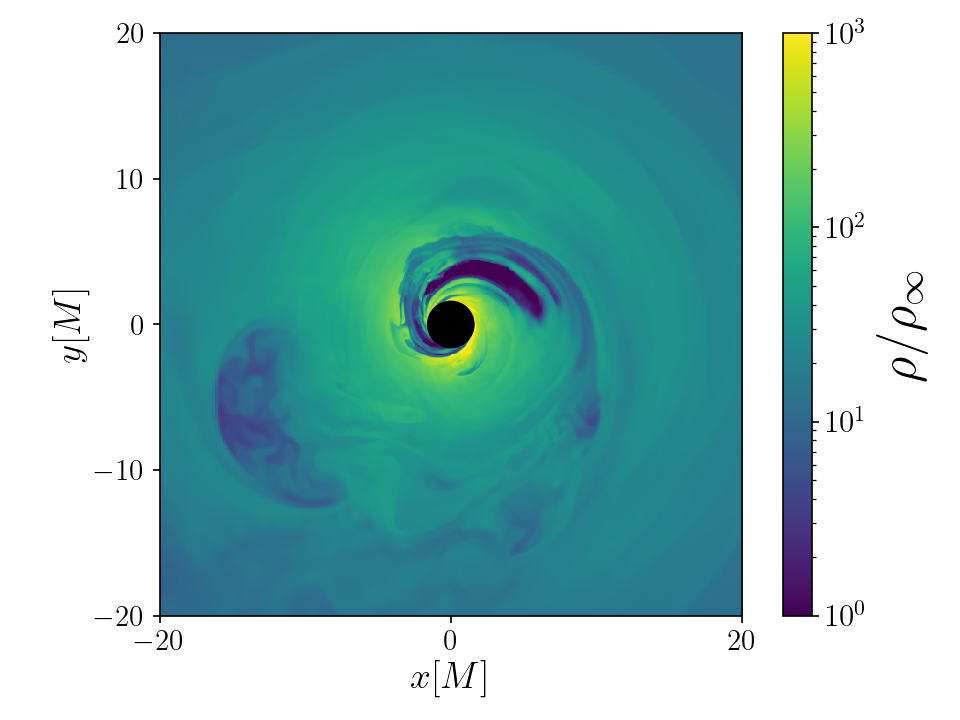} &
\includegraphics[width=0.2\linewidth,trim={\x cm \x cm \x cm
    \x cm},clip]{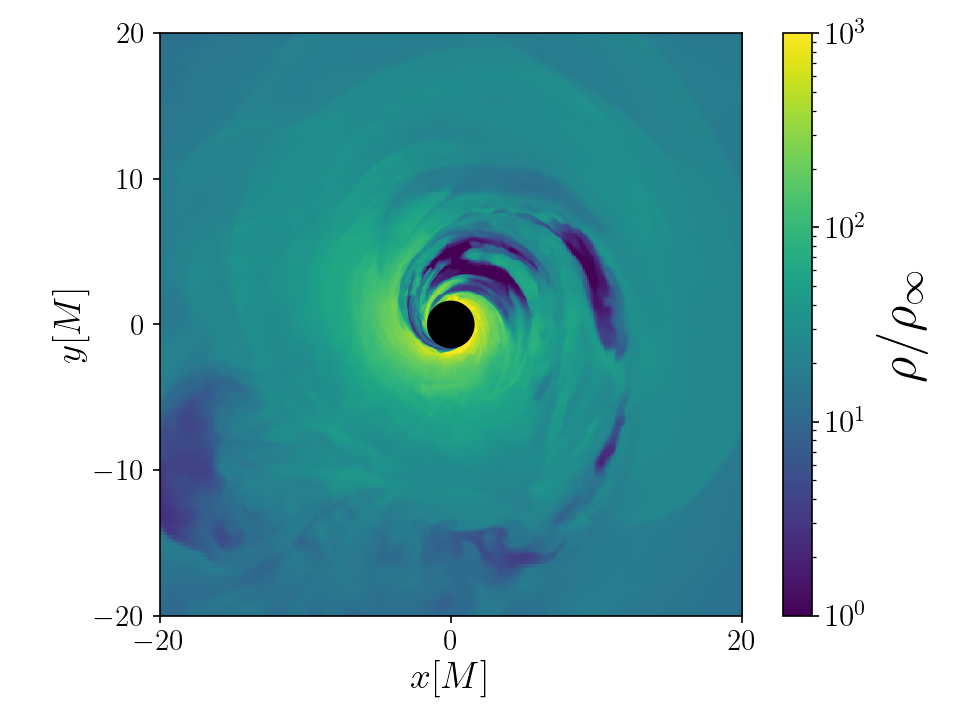} &
\includegraphics[width=0.2\linewidth,trim={\x cm \x cm \x cm
    \x cm},clip]{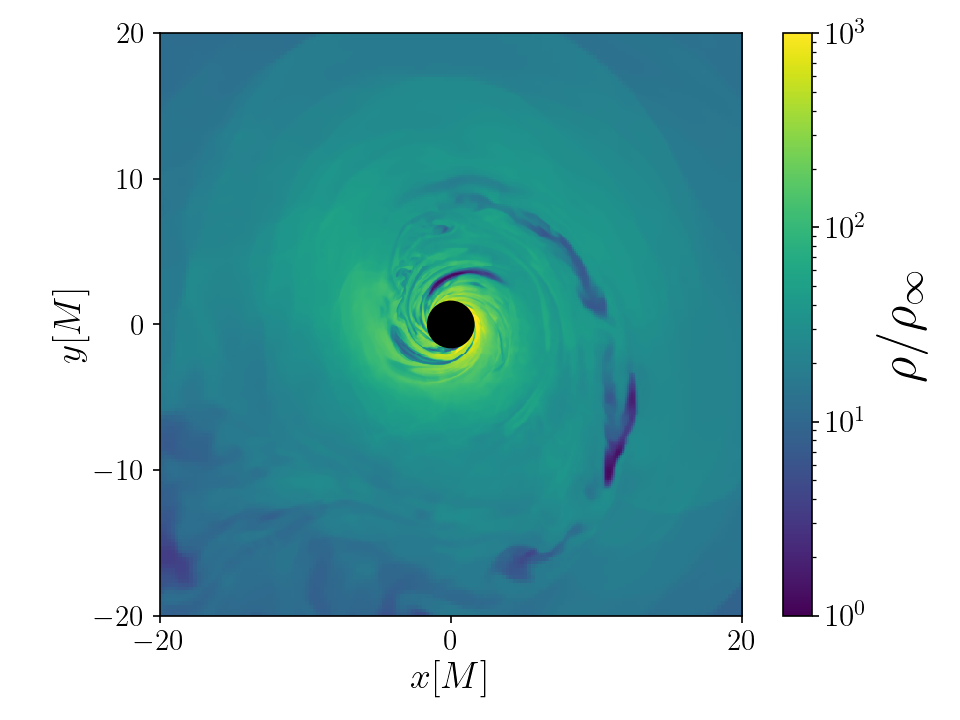}
\end{tabular}
\caption{A sequence of density maps showing the evolution of a magnetic flux eruption, which causes turbulence in the flow around the black hole, and its subsequent removal from the black hole’s vicinity downstream.}\label{fig:app2}
\end{figure*}

\section{Variability of mass accretion rate and magnetic fluxes at the horizon}\label{app2}

\begin{figure*}
\includegraphics[width=0.32\linewidth]{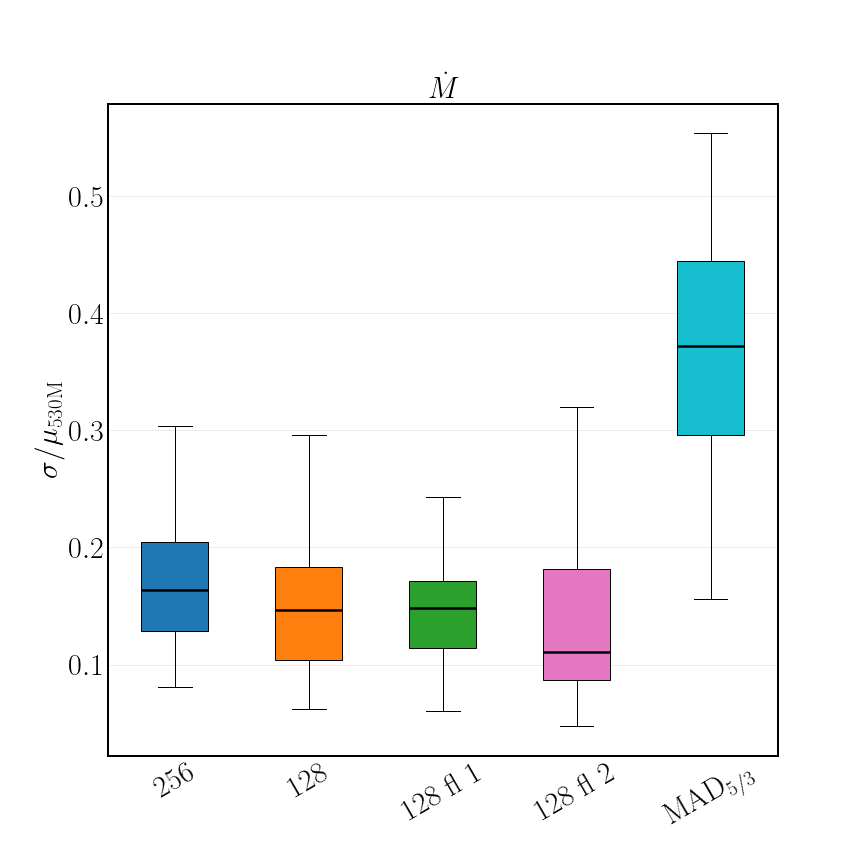}
\includegraphics[width=0.32\linewidth]{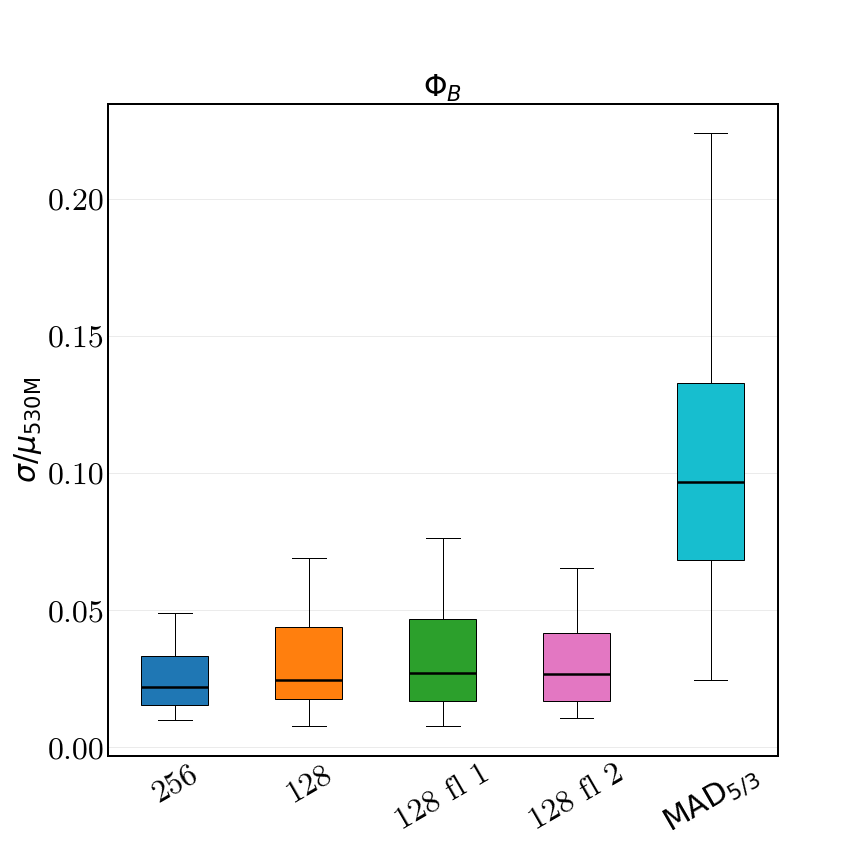}
\includegraphics[width=0.32\linewidth]{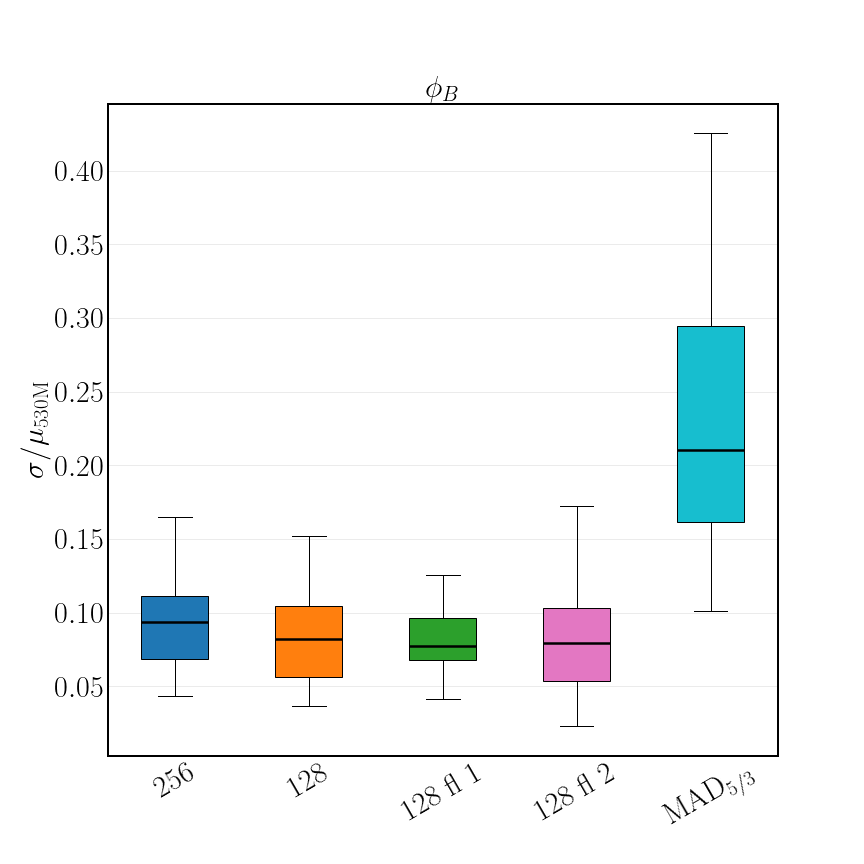}
\caption{Variation in mass accretion rate ($\dot{M}$), magnetic flux ($\Phi_B$), and normalized
  magnetic flux ($\Phi_B/\sqrt{\dot{M}}$) threading the horizon for various
  numerical and physical parameters of the simulations.}\label{fig:app4}
\end{figure*}

Figure~\ref{fig:app4} shows variation $(\sigma/\mu)_{\rm 530M}$ of mass accretion
rate, magnetic field flux and normalized magnetic field flux threading the
event horizon. The variations are computed for the fiducial BHL model and compared
to the same model calculated on a lower-resolution grid (128 grid zones as a
base resolution), two different density floor values
(fl1:$\rho_{floor}=10^{-8}\rho_\infty$; fl 2:$\rho_{floor}=10^{-9}\rho_\infty$) and for a torus-MAD model calculated using
AthenaK with the same grid and numerical parameters.
All models share $\gamma_{ad}=5/3$. Variations are computed over the interval $5{,}000$--$30{,}000M$, i.e., after
the initial transients have subsided. Variability of BHL models
appears to be converged with respect to the grid resolution and independent of the
density floor values. The difference in variability between torus-MAD
and BHL-MAD is also visible here.

\end{appendix}
\end{document}